\ifdefined\XeTeXversion\else\pdfoutput=1\fi
\documentclass[sigconf,screen,nonacm]{acmart}
\usepackage{amsmath}
\usepackage{booktabs}
\usepackage{array}
\usepackage[normalem]{ulem}
\usepackage{wrapfig}
\newcolumntype{P}[1]{>{\raggedright\arraybackslash}p{#1}}
\usepackage{graphicx}
\usepackage{tikz}
\usepackage{color}
\usepackage{xcolor}
\definecolor{revisionpink}{RGB}{0,0,0}
\newcommand{\dimrevision}[1]{\leavevmode{\color{revisionpink}\relax#1}}
\AtBeginDocument{\hypersetup{hidelinks,allcolors=black}}
\usetikzlibrary{arrows.meta,positioning,calc}
\graphicspath{{figures/}}
\newcommand{\CAEC}{CA-EC}

\newcommand{\para}[1]{\noindent {\bf #1}}

\newcommand{\softpara}[1]{\underline{#1}}

\newcommand{\eat}[1]{}

\newcommand{\blue}[1]{#1}
\newcommand{\red}[1]{#1}
\newcommand{\cblack}{\color{black}} %

\newenvironment{packedenumerate}{\begin{enumerate}}{\end{enumerate}}

\usepackage{etoolbox}
\newif\ifarxivmark
\arxivmarkfalse
\newif\ifarxivmarkappendix
\arxivmarkappendixfalse
\newcommand{\arxivnew}[1]{\ifarxivmark\leavevmode{\color{blue}\relax#1}\else#1\fi}
\ifdefined\DeclareCaptionFont\DeclareCaptionFont{arxivblue}{\color{blue}}\fi
\newcommand{\arxivnewpart}{%
  \ifarxivmark\ifarxivmarkappendix
    \color{blue}%
    \csappto{@floatboxreset}{\color{blue}}%
    \ifdefined\captionsetup\captionsetup{font+=arxivblue}\fi
  \fi\fi}

\title[A Learned Quantum Compiler]{Automating Coherent-Error Compensation with a Learned Quantum Compiler}

\author{Zian Wang}
\affiliation{%
  \institution{Stony Brook University}
  \city{Stony Brook}
  \state{NY}
  \country{USA}}

\author{Himanshu Gupta}
\affiliation{%
  \institution{Stony Brook University}
  \city{Stony Brook}
  \state{NY}
  \country{USA}}


\begin{document}
\begin{abstract}
Coherent errors can accumulate rapidly in quantum circuits; effective compensation requires deciding what hardware behavior to measure and how those measurements should modify a target circuit.
Existing context-aware compilers rely on manually chosen diagnostics and hand-derived correction rules that may require redesign when hardware changes. We present a learning-based quantum compiler that jointly learns what to measure on the hardware and how to use those measurements to correct a target circuit. For a given circuit, a learned selector chooses a bounded set of short probes, and a graph neural network combines their measured responses with circuit structure to select legal correction actions and angles.
The model supports end-to-end training from measured circuit-quality feedback, without requiring noise-model parameters or oracle probe/correction labels. Its learned policy is device-specific but shared across target circuits, amortizing training across workloads and enabling correction of unseen circuits without per-circuit retraining.

We evaluate the full method using hardware-derived local training followed by fixed-weight deployment on three IBM Heron r2 QPUs under later hardware states. On 32 held-out 11-qubit circuits per device, the method reduces mean residual state infidelity by factors of \(1.7\times\)--\(3.0\times\) relative to no correction and achieves higher mean fidelity than dynamical decoupling and the tested CA-EC implementation.
Separately, a reduced-budget experiment demonstrates that live QPU measurements can train the model from random initialization, improving fidelity over no correction on all 32 held-out circuits.

\end{abstract}

\maketitle

\raggedbottom
\section{Introduction}
\label{sec:introduction}

\para{Motivation for Compile-Time Correction.}
Quantum processors are noisy, and their noise characteristics evolve
over time~\cite{ibmcalibration}.
Quantum error correction (QEC) protects encoded information through
repeated syndrome measurements and recovery, but requires substantial
physical-qubit
redundancy. For example, a demonstrated distance-7 surface-code memory
used 101 physical qubits to protect one logical
qubit~\cite{google2025belowthreshold}. Such resource demands are a
major barrier to practical quantum computing.
Reducing the physical resources required for reliable computation could
therefore substantially accelerate the realization of useful quantum
computers.

A {\em complementary} approach is to suppress physical errors through compiler
transformations without introducing the physical-qubit redundancy of QEC.
Coherent errors are a particularly valuable target: their systematic
deviations can accumulate constructively across gates, allowing even
small coherent components to become a dominant source of circuit
infidelity~\cite{seif2024}.
These unitary deviations can, in principle, be compensated by suitable
inverse rotations guided by fresh hardware measurements.
Although compile-time unitary corrections do not remove general
incoherent noise, suppressing coherent components within their correction
space can substantially improve output fidelity.
\cblack

\para{Challenge.}
The appropriate correction for coherent errors is not a fixed property
of a gate: its operation, location, and angle depend jointly on the
target circuit, its mapping on the QPU, and the QPU's \underline{current}
behavior.
Existing context-aware approaches~\cite{seif2024} rely on hand-designed hardware
measurements and analytic correction rules for selected error channels,
so moving them to new or drifting hardware may require identifying relevant
channels, designing corresponding measurements, and deriving new
correction rules.

\blue{The challenge is to automate both the acquisition of useful hardware
information and its use in circuit correction. Standard backend calibration data provide useful summaries, but may omit signed coherent effects and circuit-dependent interactions or be stale by execution time~\cite{seif2024,ibmcalibration,ibmbackendinfo,kurniawan2024}. }

\noindent\textbf{Our Work.}
\blue{We develop a compiler that jointly learns which short QPU probes to
execute and how their measured responses should modify a target circuit.
A probe selector and a graph-based correction model are trained end to
end from measured circuit-quality feedback, optimizing probe choices
for the quality of the corrected circuit without oracle probe/correction
labels or access to noise-model parameters.}
Given an executable mapped circuit \(C\), the compiler
selects a bounded set \(P_C\) of short probes tailored to \(C\)'s physical
qubits and interactions, and executes them on the current QPU.
A graph neural network then combines the resulting measurements with the
structure of \(C\) to determine where and how to correct the circuit,
including the parameters of the corrections. A deterministic compiler
rewrite then produces \(C_{\mathrm{corr}}\).
The learned model is backend-specific, not target-circuit-specific: its parameters are shared across circuits, enabling correction of unseen
circuits without per-circuit retraining, \blue{and fresh probe measurements allow the same fixed-weight model to adapt its corrections to different hardware noise states on that backend.}

\para{Contributions.}
Our work makes three main contributions:
\begin{packedenumerate}

    \item \textbf{Architecture.}
    We introduce a measurement-guided compiler that selects circuit-specific probes, combines fresh QPU
    measurements with the circuit structure, and produces executable
    corrections. Its model is shared across target circuits, enabling correction of unseen circuits without per-circuit retraining.

    \item \textbf{Training.}
   \blue{We develop a reusable end-to-end training pipeline that learns backend-specific probing and correction policies, replacing hand-designed probe-selection and analytic correction rules. The model jointly learns discrete choices and continuous parameters from measured circuit quality, without oracle probe and correction labels or access to noise-model parameters.}

    \item \textbf{QPU Evaluation.}
    We evaluate full-scale models trained using a local simulator
configured with hardware-derived response profiles
    and deployed with fixed weights on three IBM Heron r2
    QPUs under later hardware states. They reduce residual state
    infidelity by factors of \(1.7\times\)--\(3.0\times\) on 32
    held-out circuits and achieve higher mean fidelity than dynamical decoupling and the tested
    \CAEC~\cite{seif2024} implementation. \blue{Ablations identify learned probing, measurement freshness, and graph-based correction modeling as key design choices.}
\end{packedenumerate}

\raggedbottom
\section{Background, Problem, and Related Work}
\label{sec:background}

\para{Incoherent and Coherent Errors.}
Quantum hardware noise generally contains both incoherent and coherent
components. Incoherent errors, such as relaxation, stochastic dephasing,
and random Pauli errors, vary across executions or arise from
irreversible processes. Independent errors occurring with probability
\(p\) per operation do not accumulate in a common direction; over
\(r\) operations, their leading contribution to infidelity scales as
\(O(rp)\)~\cite{seif2024}.
In contrast, a coherent error is a systematic unitary deviation. For
example, an ideal gate \(U\) may be implemented as
\(\widetilde{U}=E_P(\epsilon)U\), where
\(E_P(\epsilon)=\exp(-i\epsilon P/2)\), \(P\) is a Pauli generator,
and \(\epsilon\) is a signed angle. If the same error remains aligned
over \(r\) occurrences, its angle can grow as \(r\epsilon\), producing
small-angle infidelity of order \(O(r^2\epsilon^2)\).
Thus, even a small coherent component may become increasingly
significant in deeper circuits.

Because a coherent error has a consistent direction, it can in principle
be compensated by an inverse rotation \(E_P(-\epsilon)\); incoherent
noise generally has no such deterministic inverse. Our correction
actions are unitary rotations and therefore directly target only the
component of the hardware error expressible within this action space.
Other noise components remain and may be addressed by complementary
methods such as error mitigation and quantum error correction.
When successful, suppressing the coherent component within the circuit
can also reduce the noise burden on downstream mitigation
methods~\cite{temme2017,vandenberg2023}.

\para{Problem Addressed.}
Given a target circuit \(C\) mapped to a QPU, we seek a corrected
circuit \(C_{\mathrm{corr}}\) whose hardware output more closely
matches the ideal output of \(C\). Constructing
\(C_{\mathrm{corr}}\) requires choosing where to correct, which
operation to apply, and any associated correction angle, conditioned
on both the mapped circuit and the QPU's current behavior. The method
may obtain current hardware evidence by executing a bounded set of
short probe circuits, but is not given the underlying noise parameters
or model, nor oracle probe/correction labels for training examples.

\softpara{Correction Scope and Operating Conditions.}
The QPU may exhibit coherent and incoherent errors, crosstalk,
readout effects, and temporal drift. Our correction actions are unitary
rotations and therefore directly target only the error components
expressible within their action space; other noise effects may remain.
The hardware may drift between training updates or deployments; we
refresh probe measurements for each training update and before
each deployment to condition corrections on recent hardware behavior.

\softpara{Relationship to QEC.}
Quantum error correction (QEC) protects encoded logical information
through redundancy and syndrome-based recovery, including against
coherent errors~\cite{gottesman2009}, but requires substantial
physical-qubit redundancy.
Our compiler uses fresh diagnostic probes to guide corrective rotations
on physical qubits, inserting them into the target circuit or fusing
them into existing gates. It avoids additional encoding qubits, but
requires probe executions and may add gates to the target circuit.
The approaches are complementary: compiler-based suppression can reduce
the physical errors that QEC must handle.

\para{Related Work.}
Prior approaches differ in whether they modify the circuit before
execution, characterize the underlying noise, or postprocess measured
results.

\softpara{Dynamical Decoupling.}
Dynamical decoupling (DD) inserts pulse sequences into idle periods to
refocus slowly varying or time-correlated evolution~\cite{ref-21}.
Early demonstrations were largely small-scale or manually
implemented~\cite{ref-26,ref-67,ref-68}; recent work has extended DD to
larger circuits using uniform schedules~\cite{ref-25,ref-69}, staggered
sequences for crosstalk suppression~\cite{ref-56,ref-57,ref-43,ref-70},
and circuit-adaptive placement~\cite{ref-71,ref-72,ref-73,ref-74}.
Its effectiveness nevertheless depends on the available idle windows,
pulse sequence, and circuit context; added pulses can introduce error,
while adaptive variants may require many tuning executions. DD is
therefore an important pre-execution baseline, but it primarily protects
idle periods and cannot act throughout a busy circuit~\cite{seif2024}.

\softpara{Context-Aware Error Compensation.}
Some compilers suppress crosstalk by modifying circuit schedules or tuning qubit frequencies, but have limited hardware evaluation and rely on
non-scalable exact optimization~\cite{ref-75,ref-76}.
Context-aware error compensation (\CAEC{})~\cite{seif2024} was developed for IBM Eagle by using device physics and hardware characterization to select and parameterize important coherent \(Z\) and \(ZZ\) error mechanisms. Given these predefined mechanisms, it uses the target schedule and hand-derived analytic rules to predict the accumulated errors and insert or absorb inverse rotations.
Adapting \CAEC{} to a new hardware platform may require re-identifying the relevant error channels, redesigning the measurements, and deriving new device-specific correction rules; the published method does not automate this process or provide a general adaptation procedure.

\softpara{Coherent-Error Suppression.}
Prior compiler techniques suppress coherent errors by exploiting
specific gate models or physical implementations. Hidden
inverses~\cite{ref-78} choose between distinct implementations of
self-inverse gates so that compatible errors cancel within particular circuit motifs. Lao et al.~\cite{ref-79} derive compensating rotations
or recompile two-qubit unitaries for a characterized parasitic gate
error. These methods require specific error assumptions or hardware
control capabilities and are therefore not direct baselines under our
hardware interface.
Recent work~\cite{our-qcnc-26} predicts single-qubit corrections for a
restricted class of quantum circuits under a deterministic
single-qubit coherent-error model; its supervised training requires
simulator-derived correction labels, and its evaluation is simulation-only.
Randomized compiling~\cite{wallman2016} tailors coherent errors into effective stochastic noise rather than learning explicit circuit corrections.

\softpara{Learned Error Mitigation.}
Clifford data regression and related error mitigation methods use circuits with classically computable ideal outputs to learn corrections to measured results~\cite{czarnik2021,cdreff2025}.
Recent work extends the above to cross-device usage by using additional data from a new QPU~\cite{crossdev2026}.
Our method is pre-execution, and hence can be composed with the above post-execution mitigation methods, potentially reducing the residual error that those methods must address.

\softpara{Noise Characterization.}
Gate-set tomography and related techniques reconstruct explicit models
of gates or noise channels. Their measurement cost can grow rapidly with the number of qubits and operations; scalable variants rely on
assumptions such as locality, sparsity, or bounded memory
~\cite{gst2023,gstmin2023,gstlin2026,vandenberg2023,
berg2023learning}.
Such models are valuable for device diagnosis and
can inform control, but translating them into circuit corrections typically requires a separate, task-specific rule or optimization.
E.g., White et al.~\cite{ref-77} reconstruct a
non-Markovian noise model and use it offline to forecast improved
two-qubit decompositions and dynamical-decoupling sequences.
\blue{Our correction model instead learns circuit-specific corrections from measurement feedback, without requiring knowledge of the underlying noise parameters.}

\section{Probe-Conditioned Correction Architecture}
\label{sec:method}

\subsection{Architecture Overview}
\label{sec:architecture-overview}

\begin{figure}[t]
\centering
\includegraphics[width=\columnwidth]{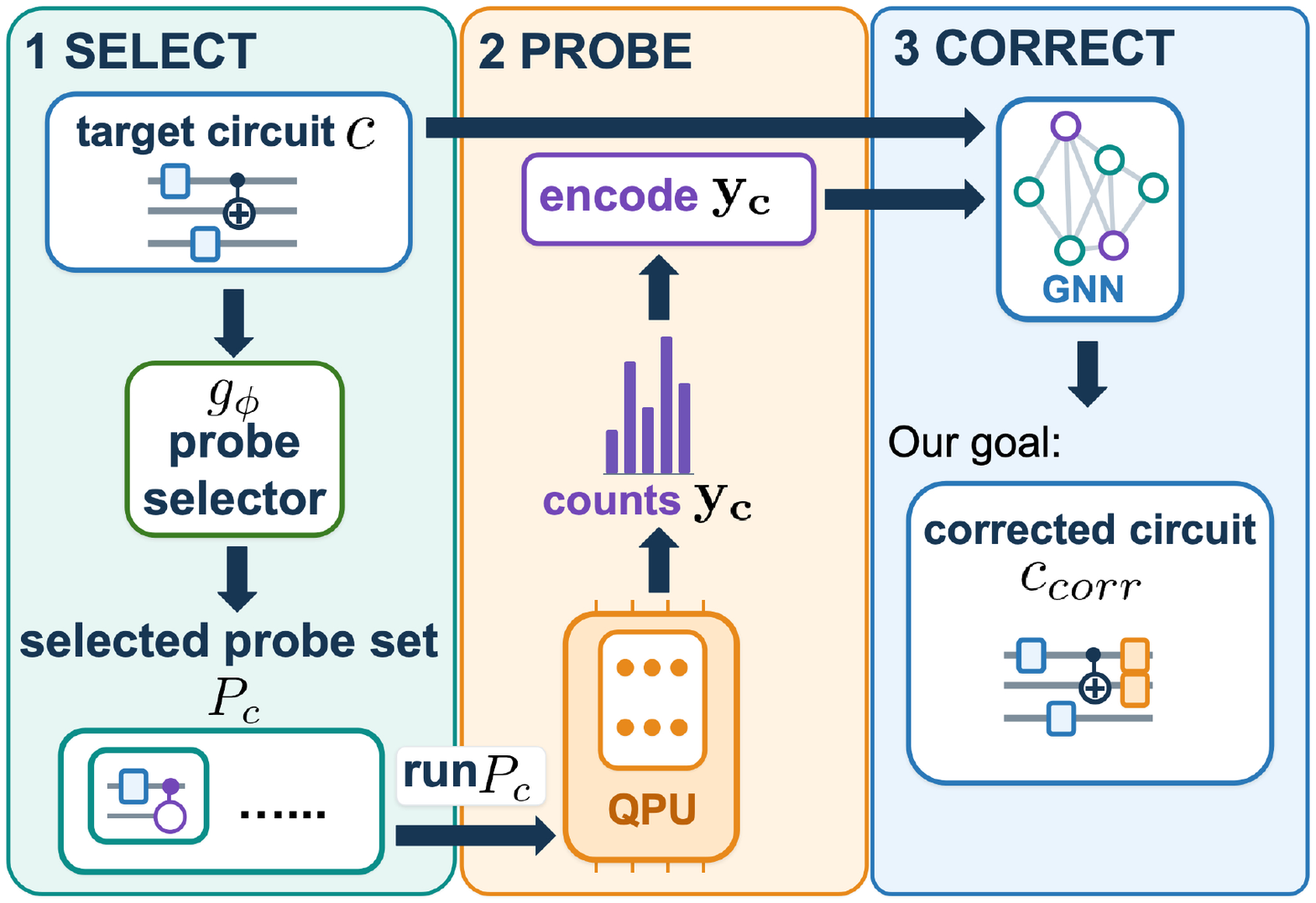}
\vspace{-22pt}
\caption{Probe-Conditioned Correction Architecture. For a \blue{target} circuit $C$, the selector chooses probes \(P_C\); the QPU returns fresh measurements \(\mathbf{y}_C\); the GNN combines \(\mathbf{y}_C\) with the circuit \(C\) to produce the corrected circuit \(C_{\mathrm{corr}}\). }
\Description{
A three-stage left-to-right pipeline labeled Select, Probe, and Correct.
In Select, the mapped target circuit $C$ is provided to a learned probe
selector $g_\phi$, which chooses a circuit-specific set of probe circuits
$P_C$. In Probe, the selected probes are executed on the QPU, producing
measurement counts $\mathbf{y}_C$, which are encoded and passed forward.
In Correct, a GNN receives both the encoded probe measurements and the
target circuit, predicts correction decisions, and produces the corrected
circuit $C_{\mathrm{corr}}$.
}
\label{fig:arch}
\end{figure}

Given an executable mapped target circuit \(C\), our compiler
produces an executable corrected circuit
\(C_{\mathrm{corr}}\) in the three inference stages described below (see Figure~\ref{fig:arch}).

\begin{subequations}
\label{eq:end-to-end-architecture}

\begin{packedenumerate}

\item \textbf{Select a circuit-specific set of probe circuits.}
The probe selector \(g_{\phi}\) uses the target circuit \(C\) to select
a bounded set of short probe circuits and predict their continuous
parameters:
\begin{equation}
    P_C = g_{\phi}(C).
    \label{eq:select-probe}
\end{equation}
Different target circuits may yield different probe sets.

\item \textbf{Measure the current QPU.}
The selected probe circuits are executed on the QPU, producing
probe outcomes \(\mathbf{y}_C\):
\begin{equation}
    \mathbf{y}_C = \operatorname{Run}_{\theta_t}(P_C).
    \label{eq:run-probe}
\end{equation}
Here, \(\theta_t\) denotes the hardware state during the probe window;
the model observes \(\mathbf{y}_C\), not \(\theta_t\).

\item \textbf{Generate and apply circuit corrections.}
The correction model \(f_{\psi}\) combines the target-circuit structure
with the probe outcomes to predict discrete correction actions
\(\mathbf{z}_C\) and their continuous angles \(\mathbf{a}_C\):
\begin{equation}
    (\mathbf{z}_C,\mathbf{a}_C) = f_{\psi}(C,\mathbf{y}_C).
    \label{eq:predict-corrections}
\end{equation}
A deterministic compiler then applies these decisions to \(C\),
producing the corrected circuit:
\begin{equation}
    C_{\mathrm{corr}}
    = \operatorname{Rewrite}\bigl(C;\mathbf{z}_C,\mathbf{a}_C\bigr).
    \label{eq:rewrite-circuit}
\end{equation}
\end{packedenumerate}
\end{subequations}

\para{Rationale and Key Learning Principles.}
The architecture is guided by three principles.

\begin{packedenumerate}
\item \textbf{Combine circuit context with current hardware evidence.}
The selector chooses circuit-specific probes using
(i) backend-specific knowledge encoded in its trained weights and
(ii) target-circuit context, including mapped qubits, gates, interactions,
parameters, and layer structure---which together indicate which aspects of backend behavior may affect the circuit's execution.
The resulting probe measurements provide fresh evidence of current
hardware behavior, which the correction model combines with circuit structure to determine correction actions and parameters.

\item \textbf{Learn probing and correction jointly.}
The usefulness of a probe depends on how its measurements guide
correction. We therefore train the probe selector and correction model
jointly from measured circuit quality, allowing probe selection and
measurement interpretation to adapt to one another rather than
optimizing hardware characterization independently.

\item \textbf{Share one QPU-specific model across circuits.}
\blue{The probe templates, correction-action types, and training procedure are reusable across QPUs.} The learned weights are QPU-specific but shared across compatible target circuits, including those not seen during training. For each target circuit, the same fixed-weight model selects circuit-specific probes and uses their fresh measurements to predict circuit-specific corrections, without per-circuit retraining.
\end{packedenumerate}
\vspace{-1pt}
The remainder of this section describes the architecture's components.
\S\ref{sec:training} explains how \(g_{\phi}\) and \(f_{\psi}\) are trained jointly.

\subsection{Correction Locations and Actions}
\label{sec:correction-action-space}

\begin{figure}[t]
\centering
\includegraphics[width=\columnwidth]{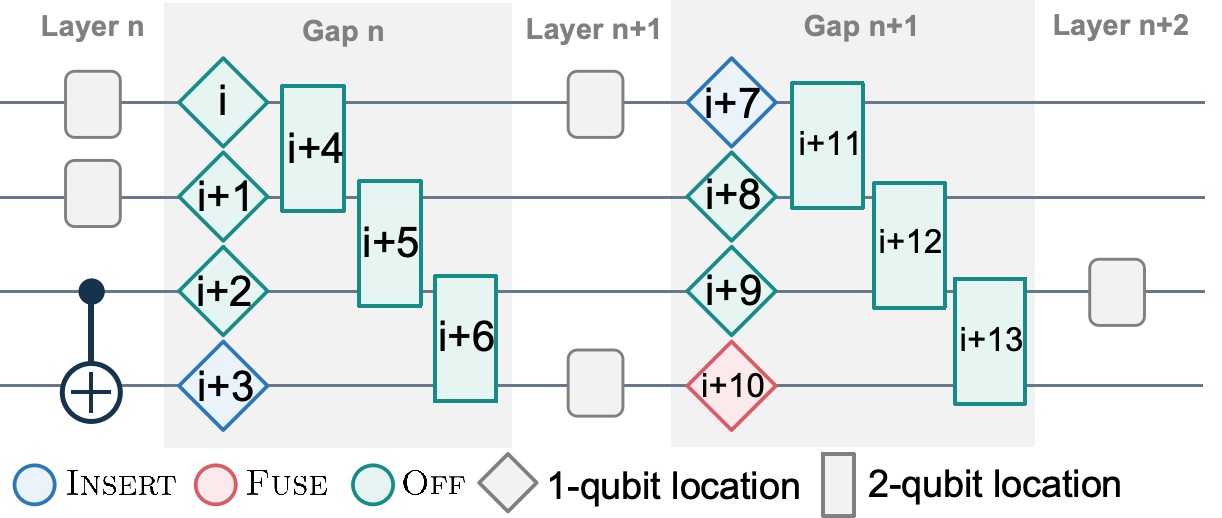}
\vspace{-18pt}
\caption{Correction locations and action types at layer gaps.}
\Description{A four-qubit circuit with three layer gaps. Diamond markers show one-qubit correction locations and rectangle markers show connected two-qubit locations. Example Off, Insert, and Fuse choices illustrate that several locations can be active in one gap and that Fuse modifies a compatible preceding gate.}
\label{fig:correction-locations}
\end{figure}

\para{Mapped Circuit and Correction Locations.}
The input \(C\) is a circuit whose logical qubits have already been
mapped to physical QPU qubits. We divide \(C\) into ordered layers,
where operations within a layer may execute in parallel, and consider
every gap before, between, and after these layers.
At each gap, we define one candidate \emph{correction location} for
every mapped qubit and every valid mapped-qubit pair. A pair is valid
if its qubits are connected and support the required operations on
the QPU.
Within each gap, locations follow a fixed canonical order: one-qubit
locations appear first in increasing physical-qubit order, followed by
two-qubit locations ordered lexicographically, with the smaller qubit
index first. Overlapping \textsc{Insert} actions are serialized in this
order, while insertions on disjoint qubits may execute in parallel.
Across all gaps in circuit order, we assign each location a unique
index \(i\) in $\mathcal{S}(C)=\{1,\ldots,N\}$.
See Figure~\ref{fig:correction-locations}.

\para{Correction Actions.}
At each location \(i\), the model selects exactly one of three
types of actions:
\begin{packedenumerate}
    \item \textsc{Off}: make no change at this location;

    \item \textsc{Insert}: insert a one- or two-qubit rotation
    \[
      U_R(\alpha)=\exp(-i\alpha R/2),
    \]
    where $R$ is a Pauli generator. For a one-qubit location,
    \(R\in\{X,Y,Z\}\); for a two-qubit location,
    \(R=P\otimes Q\), where \(P,Q\in\{X,Y,Z\}\). The rotation axis
    is a discrete choice, and \(\alpha\) is a continuous signed angle;

    \item \textsc{Fuse}: add a continuous signed angle to a compatible
    parameterized gate in the immediately preceding layer.
    For \textsc{Fuse}, the existing gate determines the correction's
support and rotation axis; the model therefore predicts only the angle
increment.
\end{packedenumerate}
Let \(\mathcal{R}_i(C)\) denote the set of Pauli generators that the
target backend can compile at location \(i\). Then, the {\bf legal action
set} at \(i\) is
\begin{equation}
    \mathcal{A}_i(C)
    =
    \{\textsc{Off}\}
    \cup
    \{\textsc{Insert}(R):R\in\mathcal{R}_i(C)\}
    \cup
    \{\textsc{Fuse}\text{, if legal}\}
    \label{eq:legal-correction-actions}
\end{equation}
Each \(\textsc{Insert}(R)\) is a separate discrete option, and
applies
\(U_R(\alpha)=\exp(-i\alpha R/2)\), where \(R\) is selected discretely
and the signed angle \(\alpha\) is predicted separately.
\textsc{Fuse} is legal only when the preceding layer contains a
compatible parameterized gate on the same qubit or qubit pair.

\softpara{\textsc{Fuse} versus \textsc{Insert}.}
If the preceding layer contains
\(U_R(\vartheta)=\exp(-i\vartheta R/2)\), then inserting a same-axis
correction \textcolor{revisionpink}{immediately after that gate}
is ideally equivalent to $
    U_R(\alpha)U_R(\vartheta)=U_R(\vartheta+\alpha)$.
Although \textsc{Insert} alone is sufficient to express such corrections, we retain \textsc{Fuse} as a separate action because their ideal equivalence does not imply the same physical cost on hardware.
\textsc{Fuse} updates the existing parameter, avoiding an additional
instruction and its associated duration and error.

\para{Model Output and Circuit Rewrite.}
At each location \(i\), the model predicts an action
\(z_i\in\mathcal{A}_i(C)\) and, for a non-\textsc{Off} action, an angle
\(a_i\). The resulting vectors \(\mathbf{z}_C\) and \(\mathbf{a}_C\)
determine the corrected circuit $C_{\mathrm{corr}} = \operatorname{Rewrite}(C;\mathbf{z}_C,\mathbf{a}_C).$

\subsection{Probe Construction and Selection}
\label{sec:probes}

The probe selector uses circuit context to choose probe circuits
within an execution budget. Their measurements provide fresh evidence
about the QPU's current behavior, whereas routinely available backend
calibration data may be outdated by execution
time~\cite{ibmcalibration,ibmbackendinfo,kurniawan2024}.
\S\ref{sec:ablations} evaluates the impact of this probe information.

\para{Candidate Probe Circuits.}
A \emph{probe} is a set of short diagnostic circuits executed
separately shortly before the target circuit. We begin with a reusable
library of probe templates. \blue{Each template specifies how to prepare the qubits in the zero state, the one state, or a superposition. A template also defines a short operation sequence that may include repeated single-qubit rotations, two-qubit ZZ rotations, or idle intervals. It also specifies the measurement bases: X, Y, or Z for single-qubit measurements, and ZX, ZY, ZZ, XZ, or YZ for two-qubit measurements. To instantiate the template on hardware, physical-qubit slots assign specific qubits to the required roles, such as targets, partners, or spectators, and continuous-angle slots specify the angles of designated rotation gates.}

\blue{We construct the library by combining these components into a fixed set of template families, drawing on commonly used diagnostic designs such as repeated-rotation and Ramsey-style probes. These general-purpose diagnostic probes provide information about rotation errors, idle phase accumulation, conditional phases, and spectator responses. The model learns to select probes and adjust eligible angles based on the measured quality of the corrected circuit. All other angles retain their template defaults.}

\blue{For a circuit \(C\), we instantiate the templates on its mapped qubits to form \red{parallel probe settings.} Each \red{probe} candidate is a complete circuit and measurement setting that can yield local records for multiple qubits or qubit pairs. Candidates that compile on the target backend form the pool \(\mathcal{T}_C\). For our experimental configuration, we construct a fixed pool of 120 candidate probe settings.} \arxivnew{App.~\ref{app:probe} gives the template library, placement rules, and encoding details.}

\para{Probe Selection and Measurement Encoding.}
From \(\mathcal{T}_C\), the selector \(g_\phi\) chooses \(K_C\)
distinct candidates and predicts their angles:
\begin{equation*}
    P_C
    =
    g_\phi(C)
    =
    \{(\tau_k,\boldsymbol{\beta}_k)\}_{k=1}^{K_C},
    \
    \tau_k\in\mathcal{T}_C,\
    K_C=\min\{K,|\mathcal{T}_C|\}.
\end{equation*}
Above, $\boldsymbol\beta_k$ contains the predicted angles of a candidate $\tau_k$, and \(K\) is the configurable probe budget per circuit.
Each selected circuit is
executed for a fixed number of shots and returns counts over its
measured bit strings. Collectively, these measurements form
\(\mathbf{y}_C\) from Equation~\eqref{eq:run-probe}.

\softpara{Measurement Encoding.} \blue{For each selected candidate, we extract and normalize counts for its designated qubits or qubit pairs from the returned count table. These local records share the same shots. A classical encoder combines each local distribution with its template, physical support, measurement basis, and executed probe angles to produce a feature. Features are associated with their corresponding correction locations and pooled into a global feature. The correction model uses the location-specific and global features to predict correction actions and angles.}

\raggedbottom
\subsection{Probe Selector and GNN-Based Correction Model}
\label{sec:model}

\para{Probe Selector Model (\(g_\phi\)).}
We implement \(g_\phi\) using a multilayer perceptron (MLP) applied
independently to each candidate probe \(\tau\in\mathcal{T}_C\).
\blue{We describe each correction location by its physical qubits, layer position, nearby gate types and angles, timing information, and whether Fuse is available. These features are summarized separately for one- and two-qubit locations and combined with each candidate probe's identifier and passed to the shared MLP to produce a hidden representation.}
A linear selection head outputs the scalar score
\(u_\phi(\tau,C)\), while a second head followed by a scaled hyperbolic
tangent predicts $\tau$'s bounded continuous probe angles.
\arxivnew{See App.~\ref{app:selector}.}

\begin{figure}
\centering
\includegraphics[width=\columnwidth]{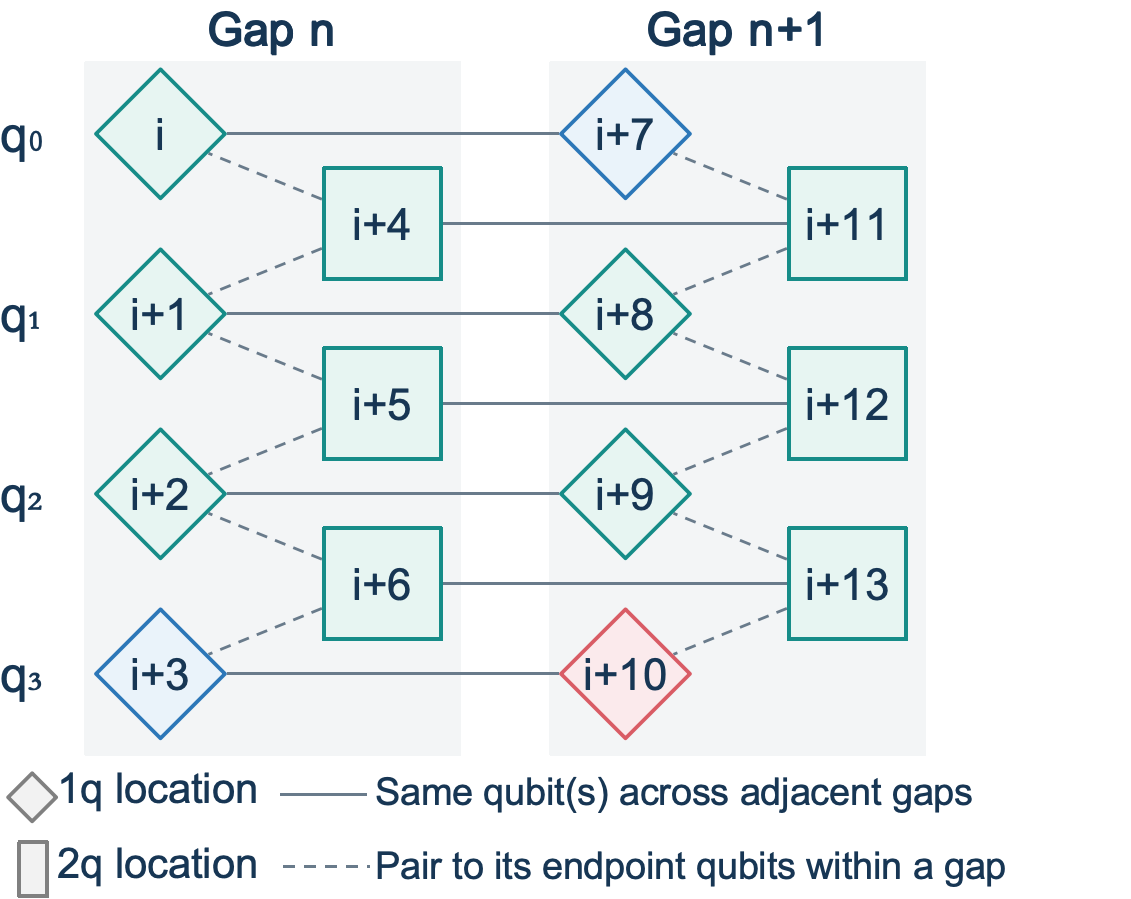}
\vspace{-18pt}
\caption{The circuit-action graph consists of correction locations (see Fig.~\ref{fig:correction-locations}) as nodes, and two types of edges.}
\Description{
A graph representation of correction locations across two consecutive
circuit layer gaps. Diamond-shaped nodes represent one-qubit correction
locations and square nodes represent two-qubit locations. Solid horizontal
edges connect locations acting on the same qubit or qubit pair across
adjacent gaps, capturing circuit order. Dashed edges within each gap connect
a two-qubit location to the one-qubit locations on its two endpoint qubits,
capturing interactions between pairwise and single-qubit corrections.
}
\label{fig:circuit-action-gnn}
\end{figure}

\para{Circuit-Action Graph.}
We represent the correction problem as a graph
\(G_C=(V_C,E_C)\)~\cite{gilmer2017}. Each correction location
\(i\in\mathcal{S}(C)\) becomes one node; its initial features describe
its physical-qubit support, position in the circuit, nearby gates and
parameters, \blue{timing information}, and legal action set. The node also receives the probe
features associated with its qubit or qubit pair, together with the
global probe feature defined in \S\ref{sec:probes}.

The graph contains two edge types. First, correction locations with the
same physical support are connected across consecutive layer gaps,
capturing circuit order. Second, at each gap, a two-qubit location is
connected to the one-qubit locations on its endpoint qubits, capturing
interactions between pairwise and single-qubit corrections. See Fig.~\ref{fig:circuit-action-gnn}.

\para{GNN Correction Model (\(f_\psi\)).}
We implement \(f_\psi\) as a graph neural network (GNN), which updates
each node's representation by combining its own features with
information from neighboring nodes. \blue{Message passing over \(G_C\) uses two layers, allowing each correction location to combine its circuit and
probe features with context from related locations.} At node \(i\), the
output heads assign a score to every legal action in
\(\mathcal{A}_i(C)\) and predict a bounded angle for each
non-\textsc{Off} option. \arxivnew{See App.~\ref{app:selector} and~\ref{app:gnn} for more details.}

\softpara{Why a GNN?}
Correction decisions depend on circuit order and on operations that
share physical qubits. The circuit-action graph explicitly represents
these relations, while shared GNN parameters allow the same model to
process circuits with different numbers of layers and correction
locations. \S\ref{sec:model-ablation} compares the GNN with
node-wise MLP and Transformer alternatives.

\para{Joint Training.}
The probe selector and correction model have separate weights
\(\phi\) and \(\psi\), respectively, but are trained jointly as described
in \S\ref{sec:training}.

\subsection{Inference and Deployment}
\label{sec:deploy}

At inference time, the learned weights are fixed and exploration is
disabled. The probe selector chooses the \(K_C\) highest-scoring
distinct probe candidates and their predicted angles. After executing these
circuits and encoding their measurements, the correction
model selects the top-scoring legal action and angle at each correction location. The deterministic rewrite
(Eqn.~(\ref{eq:rewrite-circuit})) then produces
\(C_{\mathrm{corr}}\).

The probe is rerun for each target circuit, or whenever the QPU may
have changed, allowing the fixed model to condition its corrections on
fresh hardware evidence without retraining. With \(S_{\mathrm{p}}\) shots per
selected probe, probing adds
\(K_C S_{\mathrm{p}}\) shots.
\blue{Graph construction and probe selection run on a classical computer, while probe execution and measurement take place on the QPU. After the measurements return, measurement encoding, correction prediction, and circuit rewriting also run on a classical computer, without retraining or repeatedly testing different corrections on the QPU. \S\ref{sec:costeval} quantifies the probing overhead.}
Although the learned parameter count is fixed, the cost of graph construction and
GNN inference grows with the number of correction locations and
graph edges.

\section{Training the Correction Model}
\label{sec:training}

\begin{figure*}[t]
\centering
\includegraphics[width=0.98\textwidth, height=0.32\textheight, keepaspectratio]{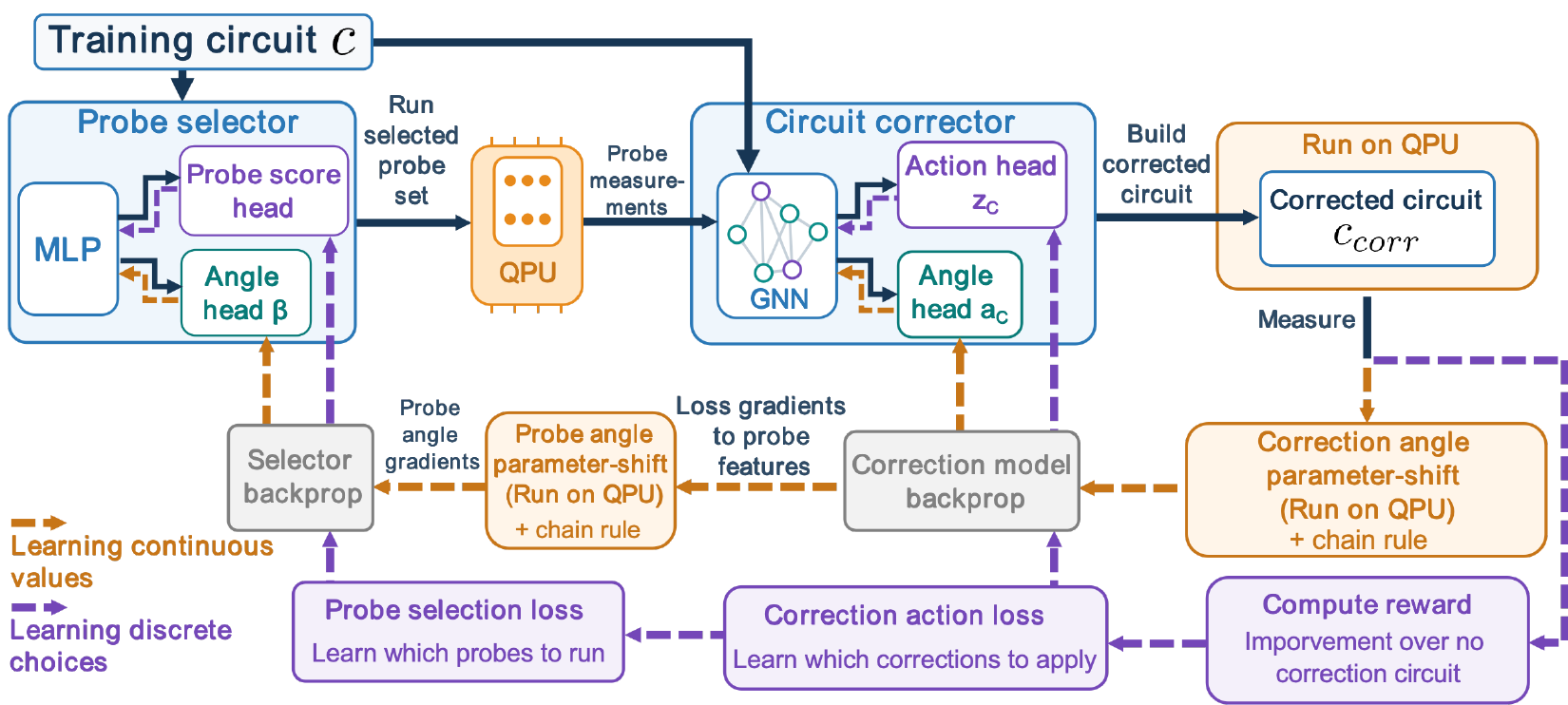}
\vspace{-8pt}
\caption{Training the Probe-Conditioned Correction Architecture.
The probe-selector
MLP and correction GNN are trained from the measured quality of the
final corrected circuit. Parameter-shift measurements train continuous
outputs (brown arrows), while the reward computation trains discrete probe and correction choices (purple arrows).}
\vspace{-8pt}
\Description{
A training-flow diagram centered on the probe-selector MLP, QPU, correction
GNN, and corrected target circuit. The target circuit enters the probe
selector, which chooses probe circuits and their angles; the probes run on
the QPU and their measurements feed the correction GNN. The GNN predicts
correction actions and angles, producing a corrected circuit that is also
executed on the QPU. The measured quality of this final circuit generates
two learning paths: parameter-shift measurements propagate gradients to the
continuous probe- and correction-angle outputs, while a reward based on
improvement over the uncorrected circuit trains the discrete probe-selection
and correction-action choices.
}
\label{fig:training-architecture}
\end{figure*}

Each training update selects and executes a probe, executes a corrected
circuit, measures its quality against the classically computed ideal
targets, and updates the model weights governing discrete choices and
continuous angles. Below, we define the training circuits and objective,
then describe the learning process. See Fig.~\ref{fig:training-architecture}.

\raggedbottom
\subsection{Training Circuits and Targets}
\label{sec:data}

Training requires circuits whose ideal outputs can be computed
classically, allowing the measured output of a corrected circuit to be
scored without knowing its optimal correction. We use four such circuit
families: bounded-bond matrix-product-state circuits, near-Clifford
circuits~\cite{czarnik2021}, anchor circuits with analytically known
outputs, and classically simulable Trotter circuits. Together, these
families provide varied entanglement levels, gate mixtures, output structures, and repeated execution patterns while keeping their
ideal outputs classically computable. The choice of these families does not constrain the circuit structures that our method can process.
Our evaluation on independently generated, held-out circuits suggests that the learned correction model
generalizes to unseen circuits within the tested workload.

We generate random instances within these families \arxivnew{(see App.~\ref{app:circuit-generation})} and classically
compute their ideal outputs. These outputs define the target
observables used by the training objective in
\S\ref{sec:objective}. Importantly, the model is not
given oracle labels specifying which probe circuits to select or which
correction actions and angles to apply.
Constructing such labels would require either a device-specific
analytic correction rule or an expensive per-circuit search over probe choices, discrete actions, and continuous angles.
Moreover, a correction label
depends on the selected probe measurements and the current hardware
state, and may therefore become stale as the QPU changes. We instead
train the model end-to-end from the measured quality of the resulting
corrected circuits.

\subsection{QPU-Measurable Training Objective}
\label{sec:objective}

To train the
model, we measure the quality of the resulting corrected
training circuit. Using output-{\em state} fidelity as a training
objective is generally impractical for arbitrary circuits because its
measurement cost grows with circuit size. Thus, we define the
objective using local Pauli observables.

A Pauli observable has the form
\(o=P_1\otimes\cdots\otimes P_n\), where
\(P_q\in\{I,X,Y,Z\}\). Its \emph{weight} is the number of non-identity
factors. Our default observable set \(\mathcal{O}_C\) contains all
weight-one Pauli observables and all weight-two Pauli products on
neighboring mapped qubits. Observables compatible with the same
measurement basis can be estimated from the same circuit executions.
For a line topology, nine global measurement settings cover the complete
set, independent of the number of qubits. This fixed number of settings
makes the objective practical for QPU training.

For a training circuit \(C\), let \(\mathbf{t}_C\) contain the classically-computed ideal expectations of the observables in \(\mathcal{O}_C\), and let
\(\mathbf{v}_{C,\theta}(\mathbf{z},\mathbf{a})\) contain their measured
expectations after applying correction actions \(\mathbf{z}\) and
angles \(\mathbf{a}\) (of circuit $C$). We train the model to reduce the following output mismatch:
\begin{equation}
E_C(\mathbf{z},\mathbf{a})
=
\frac{1}{|\mathcal{O}_C|}
\left\|
\mathbf{v}_{C,\theta}(\mathbf{z},\mathbf{a})
-\mathbf{t}_C
\right\|_2^2.
\label{eq:loss}
\end{equation}
Since each Pauli expectation lies in \([-1,1]\), the squared
difference for one observable is at most \(4\), and hence
\(E_C\in[0,4]\).
For interpretation, we define the equivalent normalized score
\begin{equation}
F_C(\mathbf{z},\mathbf{a})
=
1-\frac{E_C(\mathbf{z},\mathbf{a})}{4}.
\label{eq:proxyfidelity}
\end{equation}
Because every Pauli expectation lies in \([-1,1]\),
\(F_C\in[0,1]\), with \(F_C=1\) when all selected observable
expectations match their ideal values. We call \(F_C\) the
\emph{local-Pauli fidelity proxy}. It is an agreement score over local
observables. 

\subsection{Learning Continuous Angles}
\label{sec:trainingdetails}

The model predicts continuous angles for both probe circuits and
correction actions. Let \(a_i\) denote a correction angle at location $i$ and
\(\beta_{k,r}\) the $r^{th}$ angle of probe circuit \(k\). Because a QPU
returns measured outcomes rather than gradients, we use the
parameter-shift rule~\cite{schuld2019}. For an eligible angle
\(x\in\{a_i,\beta_{k,r}\}\), we evaluate the relevant circuit at
\(x+\pi/2\) and \(x-\pi/2\), while holding the other angles and sampled
discrete choices fixed.
When the compiled circuit structure remains fixed and the expectation
has the required sine--cosine dependence on \(x\), the parameter-shift rule expresses its exact derivative using two shifted expectation values~\cite{schuld2019}:
\begin{equation}
\frac{\partial\langle o\rangle}{\partial x}
=
\frac{
\langle o\rangle_{x+\frac{\pi}{2}}
-
\langle o\rangle_{x-\frac{\pi}{2}}
}{2}.
\label{eq:psjacobian}
\end{equation}
\blue{This is an analytic derivative rule rather than a finite-difference approximation. In practice, the expectation values in Eq.~\eqref{eq:psjacobian} are estimated from a finite number of QPU shots, introducing statistical error into the resulting gradient estimates.}
\blue{For native fractional \(R_{ZZ}\) gates on IBM Heron r2 QPUs, the two
standard shifts cannot both satisfy the hardware angle limits. We therefore
estimate \(R_{ZZ}\) correction-angle gradients using a three-point
trigonometric rule with the current gate angle and two reference angles.}
\arxivnew{App.~\ref{app:traininglimits} gives the complete estimator and discusses the effects of finite shots.}

\para{Correction Angles.}
\blue{For each correction angle \(a_i\), we apply the appropriate estimator described above to every observable in \(\mathcal{O}_C\) and obtain the loss gradient by the chain rule:}
\begin{equation}
\frac{\partial E_C}{\partial a_i}
=
\frac{2}{|\mathcal{O}_C|}
\left(
\mathbf{v}_{C,\theta}-\mathbf{t}_C
\right)^{\!\top}
\frac{\partial\mathbf{v}_{C,\theta}}{\partial a_i}.
\label{eq:correctionchain}
\end{equation}

\para{Probe Angles.}
A probe angle affects the objective indirectly through the probe
measurements. Let \(\mathbf{p}_k(\boldsymbol{\beta}_k)\) contain the
outcome probabilities of probe circuit \(k\), and let
\(\mathbf{h}_k\) denote its encoded feature. Because each outcome
probability is the expectation of a measurement projector,
Equation~\eqref{eq:psjacobian} gives
\(\partial\mathbf{p}_k/\partial\beta_{k,r}\). The remaining derivative
follows through the classical encoder and correction model:
\begin{equation}
\frac{dE_C}{d\beta_{k,r}}
=
\left[
\frac{\partial\mathbf{h}_k}{\partial\mathbf{p}_k}
\frac{\partial\mathbf{p}_k}{\partial\beta_{k,r}}
+
\frac{\partial\mathbf{h}_k}{\partial\beta_{k,r}}
\right]^{\!\top}
\nabla_{\mathbf{h}_k}E_C.
\label{eq:probechain}
\end{equation}
The first term captures the probe angle's effect on measured outcomes,
while the second captures its direct encoder dependence. We obtain
\(\nabla_{h_k}E_C\) by backpropagating
Eq.~\eqref{eq:correctionchain} through the correction model, estimate
\(\partial p_k/\partial\beta_{k,r}\) from the two shifted probe
executions, and compute the remaining derivatives by ordinary
backpropagation; see Figure~\ref{fig:training-architecture}.

\raggedbottom
\subsection{Learning Discrete Probe and Correction Choices}
\label{sec:discrete-learning}

The candidate probe circuits and legal correction actions in
Equation~\eqref{eq:legal-correction-actions} are discrete, so the
parameter-shift rule does not apply to them. We train these choices
using a score-function estimator based on the measured improvement of
the corrected circuit over an all-\textsc{Off} reference.

\para{Sampling Discrete Choices.}
The probe selector converts its candidate scores into a distribution
\(q_\phi(J\mid C)\) and samples \(K_C\) distinct candidates without
replacement. \blue{At each draw, we mix a temperature-scaled softmax over the remaining candidates with a uniform distribution to maintain exploration.}
Although the candidates are sampled sequentially and their sampled order enters
\(\log q_\phi(J\mid C)\), the selected probe circuits are submitted in
a fixed order and their measurements are encoded as a set.

After the probe returns \(\mathbf{y}_C\), correction node \(i\) forms
a masked distribution
\(\pi_{\psi,i}(\cdot\mid C,\mathbf{y}_C)\) over its legal actions in
\(\mathcal{A}_i(C)\). \blue{Correction actions use the same mixture as in probe selection, with the uniform exploration weight scaled inversely with the number of correction locations.} We initialize these distributions toward
\textsc{Off} and sample one complete
correction vector
\(\mathbf{z}=(z_1,\ldots,z_N)\). The joint distribution factorizes as
\[
    \pi_\psi(\mathbf{z}\mid C,\mathbf{y}_C)
    =
    \prod_{i=1}^{N}
    \pi_{\psi,i}(z_i\mid C,\mathbf{y}_C).
\]
This factorization avoids enumerating all joint action vectors, and it doesn't assume that the physical effects of the selected corrections are
independent, as all selected actions are compiled and measured
together.
\arxivnew{App.~\ref{app:discrete} gives the complete probe-selection and
correction-action sampling distributions.}

\para{Measured Reward.}
One training update samples \(J\), predicts the probe angles
\(\boldsymbol{\beta}\), and executes the resulting probe \(P_C\).
After receiving \(\mathbf{y}_C\), the model samples
actions \(\mathbf{z}\) and uses the predicted correction angles
\(\mathbf{a}\) to construct one concrete corrected circuit. We execute
this circuit and measure its loss
\(E_C(\mathbf{z},\mathbf{a})\).
We also execute the original (uncorrected) circuit to obtain the
reference loss \(E_0\).
We define
\begin{equation}
r_C(J,\mathbf{z},\mathbf{a})
=
\operatorname{clip}\!\left(
\frac{E_0-E_C(\mathbf{z},\mathbf{a})}
     {\max\{E_0,\varepsilon\}},
-1,1
\right).
\label{eq:pairedreward}
\end{equation}
Here, \(\varepsilon\) prevents division by zero, while clipping limits
the influence of an unusually noisy measurement. A positive reward
means that the sampled probe-and-correction configuration improves on
the all-\textsc{Off} reference.

\para{Score-Function Update.}
Let \(b_t\) be an exponential moving average of rewards from earlier
updates, and define the advantage
\(A_t=r_C(J,\mathbf{z},\mathbf{a})-b_t\). We use the score-function estimator~\cite{williams1992}, implemented through the surrogate loss $\mathcal{L}_{\mathrm{disc}}
=$
\begin{equation}
-\operatorname{stopgrad}(A_t)
\left[
\log q_\phi(J\mid C)
+
\sum_{i=1}^{N}
\log \pi_{\psi,i}(z_i\mid C,\mathbf{y}_C)
\right]
\label{eq:discrete-loss}
\end{equation}
The first term trains probe selection, while the second trains the correction action at each location. Because the reward is measured
after all selected corrections are compiled and executed together, it
captures interactions among corrections as well as noise introduced by
inserted gates. Exploration remains positive during training and is
disabled at deployment. Computing the advantage and score-function
loss from the measured values is entirely classical.

\para{Dependence on Probe Angles.}
The correction-policy term in
Eqn.~\eqref{eq:discrete-loss} also depends on the probe angles:
changing a probe angle changes both its measured outcome probabilities
and its direct encoder input. We therefore backpropagate
\(\mathcal{L}_{\mathrm{disc}}\) through the same two paths in
Eqn.~\eqref{eq:probechain}. The measured-probability path reuses
\(\partial\mathbf{p}_k/\partial\beta_{k,r}\) from the shifted probe
executions, while the direct encoder path uses ordinary
backpropagation. This contribution is combined with the continuous-loss
gradient before updating the model parameters and requires no
additional shifted probe executions. The continuous loss and discrete reward both assess the final corrected circuit, but their different scaling and clipping mean that the combined update is not generally the gradient of a single expected objective.

\subsection{QPU Training Cost and Scalability}
\label{sec:cost}

We now count the core QPU executions required by training. At update
\(t\), let \(M^P_{C_t}\) denote the number of probe angles selected for
shifting, and let \(M^{\mathrm{corr}}_{C_t}\) denote the number of individual correction angles selected for shifting. \blue{For probe and correction angles separately, we sample eligible angles uniformly without replacement up to a fixed cap per update. We rescale the sampled gradient contributions by the ratio of eligible to sampled angles.} Each angle requires \blue{two additional circuit evaluations.}

\looseness=-1
The unshifted probe requires \(K_{C_t}\) settings. Each measured
objective vector requires \(N_{\rm set}\) measurement settings. The
corrected circuit and its matched all-\textsc{Off} reference require
two unshifted objective vectors, while each shifted correction angle requires two additional vectors. If each probe setting uses
\(S_{\rm p}\) shots and each objective setting uses
\(S_{\rm o}\) shots, the core cost of \(T\) training updates is
\begin{equation}
\begin{aligned}
N_{\rm train}
={}&\sum_{t=1}^{T}\Bigl[
(K_{C_t}+2M_{C_t}^{P})S_{\rm p}
+(2+2M_{C_t}^{\rm corr})
N_{\rm set}S_{\rm o}
\Bigr]
\end{aligned}
\label{eq:traincost}
\end{equation}
\S\ref{sec:costeval} substitutes a projected training budget
into Eqn.~\eqref{eq:traincost} and converts the resulting shot
count to projected active QPU time. The estimate excludes validation,
drift monitoring, queueing, and classical computation.

\para{Scalability.}
Equation~\eqref{eq:traincost} separates per-update QPU cost from the
number of training updates required for convergence. Increasing circuit depth creates more correction locations and eligible angles, but with the fixed coordinate caps used here, it does not increase the shot count
of an individual update.  Deeper circuits may require more updates or a larger per-update budget: subsampling from a growing set of eligible
coordinates can increase gradient variance, and the single reward in Eqn.~\eqref{eq:discrete-loss} is spread over more correction locations.
Deeper circuits may also increase active
QPU time per shot as their scheduled duration grows.

Increasing circuit width may require a larger probe budget to cover
additional physical qubits, giving approximately linear growth in the
probe contribution on bounded-degree hardware. The default objective uses
nine measurement settings on our line topology; more generally, for
fixed maximum degree, its required number of settings is independent of
circuit width.

\section{Evaluation}
\label{sec:eval}

We evaluate the complete workflow across three QPUs, isolate five design choices, and quantify deployment costs.

\subsection{Experimental Methodology}
\label{sec:budgetsub}
\label{sec:setup}

\para{Training Modes and Evidence Scope.}
Executing the full-scale training campaign directly on QPUs is
impractical within our access budget. A single 100-update run under the projected training budget would require up to \(4.38\times10^{7}\) shots,
corresponding to \(1.49\)--\(3.21\) hours of projected active QPU time
(see \S\ref{sec:costeval}), excluding validation, hyperparameter selection, repeated training runs, and ablations.\footnote{At IBM's advertised Pay-As-You-Go starting price of US\$96 per minute (accessed September 7, 2026)~\cite{ibmquantumpricing}, one such run costs $\approx$  US\$8,600--US\$18,500. Thus, even ten runs on a single QPU would cost approximately US\$86,000--US\$185,000, before validation and other experimental costs.}

Thus, for the main experiments, we train our models using a {\em local
noisy-circuit simulator} configured with successive hardware-derived
{\em response profiles}. We then freeze the model weights and evaluate all
compared methods on the corresponding real QPUs under later hardware
states. Separately, to demonstrate that the learning procedure can be
driven directly by live QPU measurements, we train and evaluate a
reduced-budget configuration on a QPU in
\S\ref{sec:direct-qpu}.

\softpara{Hardware-Derived Local Training.}
A {\em response profile} is a set of hardware-derived parameters used
to configure the simulator for one backend and mapped 11-qubit region
at a particular characterization time. Each profile is constructed
from dedicated characterization measurements and the corresponding
provider snapshot. For backend-compiled circuits, the simulator returns
finite-shot counts through the same interface as the QPU. The learner
observes only these counts---not the profile parameters or simulator
gradients.

\blue{The simulator models residual coherent rotations, conditional and
spectator phase errors, phase evolution from detuning and static ZZ
coupling, relaxation, dephasing, and stochastic gate errors. Readout errors and within-window drift are not modeled\arxivnew{ (see App.~\ref{app:local-simulator})}.} It is used only for training and validation; output-state
fidelities reported in \S\ref{sec:main-eval} are based on real QPUs.
The characterization circuits are disjoint from the training,
validation, and test circuits. Table~\ref{tab:implementation} summarizes the model and full-scale local-training settings\arxivnew{; App.~\ref{app:opt} gives the remaining optimization hyperparameters}.

\begin{table}[t]
\centering
\small
\caption{Model and full-scale local-training settings.}
\vspace{-8pt}
\label{tab:implementation}
\setlength{\tabcolsep}{3pt}
\begin{tabular}{@{}p{0.37\columnwidth}p{0.58\columnwidth}@{}}
\hline
Component & Setting \\
\hline
\dimrevision{Probe selector (specified)} &
Two hidden layers of width 32, with SiLU \\

\dimrevision{Probe features} &
\dimrevision{Fixed 41/72-dimensional local features; 226-dimensional global summary} \\

Correction GNN &
\dimrevision{291/340-dimensional inputs; hidden width 32; two message-passing layers} \\

Optimizer &
AdamW \\

Learning rates &
$2\times10^{-3}$ for probe-selection and correction-action
score heads; $5\times10^{-4}$ for all other parameters \\

Unshifted angle predictions &
Probe: $[-\pi,\pi]$ rad;
correction: $[-0.7,0.7]$ rad \\

Trajectories per circuit evaluation &
6 for training, resampled at each update;
64 for validation \\
\hline
\end{tabular}
\end{table}

\para{Training, Validation, and Test Circuit Sets.}
\blue{We train locally on 100 distinct circuits drawn evenly from the four
families in \S\ref{sec:data}, using 25 response profiles that each
represent an approximately 30-minute hardware window.}
We evaluate each candidate checkpoint on the same 10 held-out validation
circuits under the latest training profile and select the checkpoint
with the largest mean paired gain over \textsc{None} in the local-Pauli
fidelity proxy.

We fix the 32 test circuits before hardware execution: 16 randomized
universal mirror circuits~\cite{proctormirror2022,hinesmirror2023}, eight
non-mirror Clifford circuits, and eight bounded near-Clifford circuits.
The mirrors span rotation-heavy, entangling-heavy, idle-heavy, and mixed
schedules. We generate test circuits from a prespecified, disjoint seed
sequence and screen them only for compilation and structural constraints,
never for hardware outcomes. Training, validation, and test circuits
use the mapped 11-qubit region and have logical depths of 24--160
before transpilation.

By default, the selector chooses \(K=90\) of 120 candidates per circuit.
\arxivnew{Appendices~\ref{app:probe} and~\ref{app:full-scale} detail candidate
construction and the training schedule, respectively.}

\para{Hardware Platforms.}
We use three 156-qubit IBM Heron r2 QPUs with heavy-hex connectivity,
selecting one 11-qubit linear path on each. The path is
14--\allowbreak13--\allowbreak12--\allowbreak11--\allowbreak18--\allowbreak31--\allowbreak32--\allowbreak33--\allowbreak34--\allowbreak35--\allowbreak19 on
\texttt{ibm\_marrakesh},
100--\allowbreak101--\allowbreak116--\allowbreak121--\allowbreak122--\allowbreak123--\allowbreak136--\allowbreak143--\allowbreak142--\allowbreak141--\allowbreak140 on
\texttt{ibm\_fez}, and
31--\allowbreak18--\allowbreak11--\allowbreak12--\allowbreak13--\allowbreak14--\allowbreak15--\allowbreak19--\allowbreak35--\allowbreak34--\allowbreak33 on
\texttt{ibm\_kingston}. All three QPUs are used for end-to-end
evaluation; \texttt{ibm\_marrakesh} is additionally used for the
direct-QPU training experiment in \S\ref{sec:direct-qpu}.

\para{Compared Methods.}
We compare four configurations: (i) \textsc{None}, the mapped target
circuit without additional error suppression; (ii) \textsc{DD}, fixed
\(X\)--\(X\) dynamical decoupling in compiler-detected idle windows
~\cite{viola1999}; (iii) \textsc{CA-EC}, the published context-aware
error-compensation rule~\cite{seif2024}; and (iv) \textsc{Ours}, our
fixed-weight correction model using a fresh circuit-specific
probe.
\arxivnew{We also evaluate a hardware adaptation of~\cite{our-qcnc-26},
whose published evaluation is simulation-only under a deterministic
single-qubit coherent-error model; the adaptation reduces mean fidelity below
\textsc{None} (see App.~\ref{app:qcnc} for details).}
For each target circuit, all four final evaluation circuits use the same
physical mapping and are submitted in a single Runtime job. We exclude
post-execution mitigation methods such as CDR~\cite{cdreff2025} from
direct comparison, as they are complementary to ours (see \S\ref{sec:background}).

The Eagle QPUs used in the original \textsc{CA-EC} study are no
longer available~\cite{ibmretiredqpus}. We therefore measure fresh
static-\(ZZ\) rates on each Heron QPU using partner-state idle-Ramsey
circuits and apply the published correction rules unchanged. This
comparison evaluates transfer of the published rule to Heron, rather
than an optimized Heron-specific redesign.\footnote{Such a redesign may
require re-identifying the relevant error mechanisms, redesigning their
measurements, and deriving new platform-specific correction rules. The
published method does not provide a general procedure for adapting these
choices to a different hardware platform.}

\phantomsection\label{sec:evalmetric}
\para{Performance Metrics and Statistics.}
For ideal output \(\lvert\psi_C\rangle\) and QPU state
\(\rho_{C,m}\), we report output-state fidelity
\begin{equation}
F_{\rm state}(C,m)=\langle\psi_C\rvert\rho_{C,m}\lvert\psi_C\rangle.
\label{eq:statefidelity}
\end{equation}
\blue{In the full-scale experiments, we use the observed frequency of the
ideal output bit string for complete mirror circuits, sampled stabilizer
expectations for non-mirror Clifford circuits, and direct fidelity
estimation (DFE)~\cite{flammia2011} for bounded near-Clifford circuits
\arxivnew{(App.~\ref{app:fidelity})}. For each circuit, all methods share
the same ideal target and measurement list, with 1024 shots per
measurement circuit. We apply no readout-error mitigation and report
means and standard errors across circuits.}

\begin{table*}[t]
\caption{Full-scale experiment results on three QPUs. Values are mean output-state fidelity \(\pm\) standard error over the 32 test circuits.
\(R_{\textsc{Ours}}\) is relative to the matched \textsc{None} result; its standard error is estimated by jointly resampling the baseline and
corrected fidelity estimates for the same test circuits.}
\vspace{-4pt}
\label{tab:mainresult}
\centering
\setlength{\tabcolsep}{6pt}
\renewcommand{\arraystretch}{1.05}
\begin{tabular}{@{}lccccc@{}}
\toprule
& \multicolumn{4}{c}{Mean output-state fidelity \(F\)} & \\
\cmidrule(lr){2-5}
QPU & \textsc{None} & \textsc{DD} & \textsc{CA-EC} &
\textsc{Ours} & \(R_{\textsc{Ours}}\) \\
\midrule
\texttt{ibm\_marrakesh} &
$.6936\!\pm\!.0166$ & $.7328\!\pm\!.0078$ & $.6973\!\pm\!.0174$ &
$\mathbf{.8700\!\pm\!.0257}$ & $\mathbf{(2.357\!\pm\!.373)\times}$ \\
\texttt{ibm\_fez} &
$.6049\!\pm\!.0364$ & $.7516\!\pm\!.0101$ & $.6546\!\pm\!.0262$ &
$\mathbf{.7696\!\pm\!.0594}$ & $\mathbf{(1.715\!\pm\!.376)\times}$ \\
\texttt{ibm\_kingston} &
$.6407\!\pm\!.0047$ & $.6914\!\pm\!.0194$ & $.6499\!\pm\!.0062$ &
$\mathbf{.8816\!\pm\!.0162}$ & $\mathbf{(3.034\!\pm\!.459)\times}$ \\
\bottomrule
\end{tabular}
\vspace{-8pt}
\end{table*}

\subsection{End-to-End Hardware Performance Across QPUs}
\label{sec:main-eval}

For each QPU, we freeze the backend-specific checkpoint selected as
described in \S\ref{sec:setup} and evaluate it with fresh probes on the
held-out circuits on the corresponding real QPU under a later hardware
state. Thus, the experiment jointly tests generalization to unseen
circuits, transfer from local training to the real QPU, and robustness
to temporal hardware changes. \arxivnew{See App.~\ref{app:full-scale} for the complete training configuration.}

For a method \(m\), we summarize the reduction in mean residual
infidelity as
\begin{equation}
R_m =
\frac{1-\overline{F}_{\textsc{None}}}
     {1-\overline{F}_m},
\label{eq:infidelityreduction}
\end{equation}
where \(R_m=2\times\) means that half of the baseline residual infidelity is removed.

\para{Results.}
Table~\ref{tab:mainresult} shows that \textsc{Ours} achieves the highest mean output-state fidelity among the compared methods on all
three QPUs.
Relative to \textsc{None}, \textsc{Ours} reduces mean residual state
infidelity by factors of approximately \(1.7\times\)--\(3.0\times\),
equivalent to removing 41.7\%--67.0\% of the baseline infidelity.
The margin over \textsc{DD} is smaller
on \texttt{ibm\_fez} than on the other two devices \blue{and within the reported standard error}, indicating that the magnitude of the benefit varies across the evaluated settings.
Because these fidelities are measured on the corrected circuits, the
gains already account for any noise introduced by the correction gates.

\begin{figure}
\centering
\includegraphics[width=0.9\columnwidth]{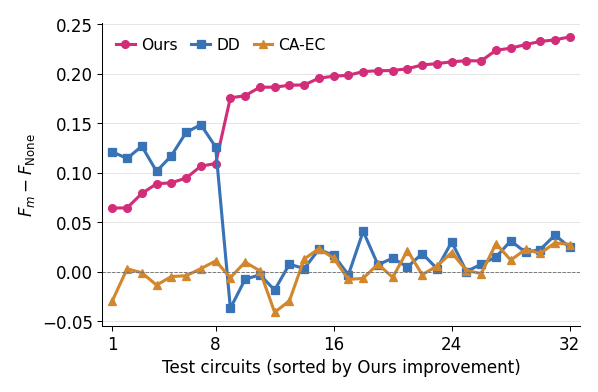}
\vspace{-11pt}
\caption{Paired output-state-fidelity change relative to \textsc{None}
on the 32 \texttt{ibm\_marrakesh} test circuits, sorted by the gain from
\textsc{Ours}. The first eight are idle-heavy circuits.}
\Description{A line plot of fidelity change for 32 circuits. The proposed
method is positive on every circuit; dynamical decoupling is higher on
eight idle-heavy circuits and the proposed method is higher on the other
24.}
\label{fig:per-circuit-gain}
\end{figure}

\softpara{Per-Circuit View.} Figure~\ref{fig:per-circuit-gain} complements the three-QPU comparison
with a per-circuit view on \texttt{ibm\_marrakesh}. On that QPU,
\textsc{Ours} improves all 32 circuits over \textsc{None} and exceeds
\textsc{CA-EC} on all 32.  \textsc{DD} is better on the eight idle-heavy circuits because its refocusing sequence is specifically designed for long idle windows. However, \textsc{Ours} still gains 0.0645--0.1094 over \textsc{None} there, but trails \textsc{DD} by 0.0127--0.0566. On the other 24 circuits, \textsc{Ours} gains 0.1758--0.2373 over \textsc{None} and exceeds \textsc{DD} by 0.1611--0.2129. Thus Table~\ref{tab:mainresult} establishes that the mean advantage is not confined to one QPU, while the finer-grained Marrakesh result shows that the gain on that device is not driven by only a few favorable circuits. \textsc{DD} nevertheless remains a strong specialized method for idle-dominated workloads.

\raggedbottom
\subsection{Direct-QPU Training Feasibility}
\label{sec:direct-qpu}

This experiment tests whether live QPU measurements can train the model
from random initialization. All probe responses and training measurements
are obtained directly from the QPU, without local simulation.

\para{Experimental Setup.} \blue{On \texttt{ibm\_marrakesh}, we use 30 distinct
training circuits and 32 unseen test circuits from the four families in
\S\ref{sec:data}, all with 11 qubits and logical depth 14. We fix probe
selection, learn four probe angles, and restrict corrections to
\textsc{Off} and \textsc{Fuse}. The 30 updates used 39 minutes of active
QPU time, including probing but excluding testing. We evaluate the final
checkpoint without validation-based selection, using DFE with 128 shots
per sampled observable.} \arxivnew{App.~\ref{app:qpu-config} details the
update and measurement procedures.}

\begin{figure}
\centering
\includegraphics[width=.7\columnwidth]{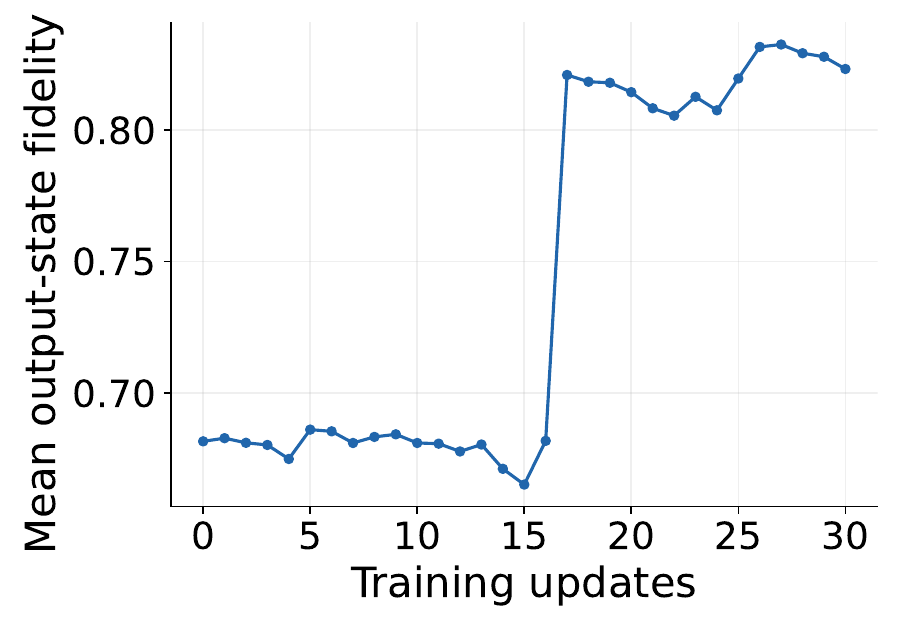}
\vspace{-12pt}
\caption{Direct-QPU Training Experiment (\S\ref{sec:direct-qpu}). Mean test output-state fidelity, over the 30 training updates.}
\Description{
A line plot of mean output-state fidelity versus training update from 0 to
30. Fidelity begins near 0.68 and fluctuates slightly during roughly the
first 15 updates. Around update 16, it rises sharply to approximately 0.82.
It then remains near 0.81--0.83 for the rest of training, with smaller
fluctuations, and ends at approximately 0.823 after 30 updates.
}
\label{fig:qpu-training-dynamics}
\end{figure}

\para{Results.} Figure~\ref{fig:qpu-training-dynamics} shows that mean test fidelity reaches 0.8232 after 30 optimizer updates, compared with 0.6816 at initialization and 0.6860 for the uncorrected \textsc{None} baseline. The first checkpoint even lowers the fidelity a little, but the final checkpoint achieves higher measured fidelity than \textsc{None} on all 32 unseen test circuits.
Around update 16, the sharp increase occurs as the learned scores for \textsc{Fuse} overtake those for \textsc{Off} at many locations. Because action selection is discrete, changes in scores can produce a sudden improvement in fidelity. Overall, this experiment demonstrates that direct-QPU measurements can train the correction model to improve performance on unseen circuits.

\subsection{Ablation Studies}
\label{sec:ablations}

We study five questions about the probe measurements, objective, probe budget, shot budget, and circuit representation of our method.
Within each panel of Table~\ref{tab:ablation-summary}, variants requiring training are trained independently from scratch with the same setup and
seed, changing only the factor studied.
All variants are evaluated on the same held-out circuits on
\texttt{ibm\_marrakesh}. The panels use different \textsc{None}
baselines, so comparisons should be made only within panels.

\phantomsection
\label{sec:probeablation}
\para{Value of probe measurements.}
Table~\ref{tab:ablation-summary}(a) tests whether circuit-specific probe
measurements improve correction beyond what circuit context and standard
calibration fields alone provide. The full-probe model receives its
selected-probe measurements; calibration-only receives the complete set
of IBM-reported backend calibration data available for the mapped qubits
and couplings, including coherence times and reported gate and readout
error rates~\cite{ibmbackendinfo}; and No-probe receives an all-zero probe
feature. Only full-probe improves substantially, whereas the other two
variants select \textsc{Off} at nearly every location and remain near
\textsc{None}. We further examine probe selection and freshness.
For probe selection, Random probe uses a fresh random subset of 90 of the
120 candidates for each circuit during training and testing, instead of
learning the probe selector. It improves mean fidelity from 0.6900 to
0.7584, but remains below the full-probe result of 0.8562.
For freshness, Stale probe uses the same fixed model and selected probes but reuses probe measurements collected approximately six hours before the test execution, instead of collecting fresh measurements. Its mean fidelity is 0.6725, compared with 0.6900 for None. When probes are collected fresh, the elapsed time between probe execution and corrected-circuit execution ranged from tens of seconds to a few minutes, dominated by queueing.
Thus, probe measurements are valuable, learned selection
improves their utility, and stale measurements can be harmful.

\phantomsection
\label{sec:abl-obs}
\para{Local-observable training objective.}
Table~\ref{tab:ablation-summary}(b) tests how much local correlation
information the training proxy needs. \(\mathcal{O}_1\) contains all
single-qubit \(X,Y,Z\) observables; \(\mathcal{O}_2\) additionally
contains all neighboring two-qubit Pauli products; and
\(\mathcal{O}_3\) further adds all consecutive three-qubit Pauli
products. With all other choices fixed, every objective improves over
\textsc{None}; adding two-qubit correlations raises mean fidelity from
0.8500 to 0.8599, while adding three-qubit correlations changes it by
only \(-0.0012\).
These results support \(\mathcal{O}_2\) as a practical operating point:
\(\mathcal{O}_3\) requires additional measurements but provides no higher measured fidelity here.

\phantomsection
\label{sec:abl-probebudget}
\para{Probe-budget sensitivity.}
\blue{The probe budget $K$ restricts the compiler to selecting and executing at most $K$ distinct probe settings for each target circuit, limiting the hardware measurements it can collect to guide circuit correction. We jointly train the probe selector and correction model from scratch for each probe budget $K \in \{5,10,20,\ldots,90\}$, using the same budget during training and testing. Table~\ref{tab:ablation-summary}(e) reports mean output-state fidelity for each probe budget. Fidelity increases from 0.7009 at $K=5$, close to the uncorrected baseline of 0.7011, to 0.8289 at $K=40$. Beyond $K=40$, fidelity dips slightly at $K=50$ and then increases monotonically, reaching the highest observed fidelity of 0.8873 at $K=90$. At fixed shots per probe, $K=40$ retains 68.6\% of the improvement over \textsc{None} achieved at $K=90$ with a 55.6\% smaller probe budget. At $K=70$, fidelity reaches 0.8699, retaining 90.7\% of that improvement with a 22.2\% smaller probe budget. These results show that a substantial fraction of the correction benefit can be obtained with smaller probe budgets, although $K=90$ achieves the best measured fidelity. The small decrease from $K=40$ to $K=50$ should not be interpreted as a consistent advantage of one budget over another without accounting for training and measurement variability.}

\phantomsection
\label{sec:abl-shots}
\label{sec:trainingvalidation}
\para{Shot-budget sensitivity.}
Table~\ref{tab:ablation-summary}(c) jointly varies the shots per
training measurement setting and per deployment probe from 256
to 16384. Final output-state fidelity measurements remain fixed
at 1024 shots per setting.
Performance improves substantially from 256 to 1024 shots.
At 1024
shots, the model retains 98.8\% of the best observed fidelity
improvement over \textsc{None}, achieved at 8192 shots, while using
one eighth of that budget. This supports 1024 shots as
a practical cost--performance operating point for our experiments.

\phantomsection
\label{sec:model-ablation}
\para{Correction-model architecture.}
Table~\ref{tab:ablation-summary}(d) compares our GNN with
(i) a node-wise MLP without message passing, and
(ii) \blue{a Transformer with sparse attention along the circuit-action graph\arxivnew{ (see App.~\ref{app:ablation-architectures})}.}
\blue{All three models receive the same input information and use the same training budget.}
The GNN reaches
\(F=0.8834\), compared with 0.7211 for the MLP and 0.5569 for the
Transformer.
\blue{Our GNN performs best, highlighting the benefit of message passing.}

\begin{table}[t]
\caption{Ablation results. \(F\) is the mean output-state fidelity,
\(\Delta F=F-F_{\textsc{None}}\), and \(R_m\) is the residual-infidelity
reduction factor. Each panel has its own matched \textsc{None} baseline;
boldface marks the best observed fidelity within that panel.}
\vspace{-7pt}
\label{tab:ablation-summary}
\label{tab:probeinput}
\label{tab:proxyhardware}
\label{tab:shotshardware}
\label{tab:architecturehardware}
\centering
\setlength{\tabcolsep}{4pt}
\renewcommand{\arraystretch}{1.02}
\begin{tabular}{@{}lrrr@{}}
\toprule
\multicolumn{4}{c}{\textbf{(a) Probe information}} \\
Variant & \(F\) & \(\Delta F\) & \(R_m\) \\
\midrule
\textsc{None} & 0.6900 & --- & \(1.000\times\) \\
Full probe (\textsc{Ours}) & \textbf{0.8562} & \textbf{+0.1661} &
\(\mathbf{2.155\times}\) \\
Calibration only & 0.6915 & +0.0015 & \(1.005\times\) \\
Stale probe & 0.6725 & -0.0175 & \(0.947\times\) \\
Random probe & 0.7584 & +0.0684 & \(1.283\times\) \\
No probe & 0.6944 & +0.0044 & \(1.014\times\) \\
\addlinespace[3pt]
\multicolumn{4}{c}{\textbf{(b) Local-observable objective}} \\
Objective & \(F\) & \(\Delta F\) & \(R_m\) \\
\midrule
\textsc{None} & 0.6814 & --- & \(1.000\times\) \\
\(\mathcal{O}_1\) & 0.8500 & +0.1687 & \(2.125\times\) \\
\(\mathcal{O}_2\) (\textsc{Ours}) & \textbf{0.8599} & \textbf{+0.1785} &
\(\mathbf{2.274\times}\) \\
\(\mathcal{O}_3\) & 0.8587 & +0.1774 & \(2.256\times\) \\
\addlinespace[3pt]
\multicolumn{4}{c}{\textbf{(c) Shots per setting}} \\
No.\ of shots & \(F\) & \(\Delta F\) & \(R_m\) \\
\midrule
\textsc{None} & 0.6819 & --- & \(1.000\times\) \\
256 & 0.7990 & +0.1172 & \(1.583\times\) \\
512 & 0.8042 & +0.1224 & \(1.625\times\) \\
1024 (\textsc{Ours}) & 0.8603 & +0.1785 & \(2.278\times\) \\
4096 & 0.8515 & +0.1697 & \(2.143\times\) \\
8192 & \textbf{0.8625} & \textbf{+0.1806} &
\(\mathbf{2.313\times}\) \\
16384 & 0.8330 & +0.1511 & \(1.905\times\) \\
\addlinespace[3pt]
\multicolumn{4}{c}{\textbf{(d) Correction-model architecture}} \\
Circuit model & \(F\) & \(\Delta F\) & \(R_m\) \\
\midrule
\textsc{None} & 0.7042 & --- & \(1.000\times\) \\
GNN (\textsc{Ours}) & \textbf{0.8834} & \textbf{+0.1792} &
\(\mathbf{2.537\times}\) \\
MLP & 0.7211 & +0.0169 & \(1.061\times\) \\
Transformer & 0.5569 & -0.1473 & \(0.668\times\) \\
\addlinespace[3pt]
\multicolumn{4}{c}{\textbf{(e) Probe budget}} \\
Probe budget \(K\) & \(F\) & \(\Delta F\) & \(R_m\) \\
\midrule
\textsc{None} & 0.7011 & --- & \(1.000\times\) \\
5  & 0.7009 & -0.0002 & \(0.999\times\) \\
10 & 0.7133 & +0.0122 & \(1.043\times\) \\
20 & 0.7315 & +0.0304 & \(1.113\times\) \\
30 & 0.7424 & +0.0413 & \(1.160\times\) \\
40 & 0.8289 & +0.1278 & \(1.747\times\) \\
50 & 0.8270 & +0.1259 & \(1.728\times\) \\
60 & 0.8347 & +0.1336 & \(1.808\times\) \\
70 & 0.8699 & +0.1688 & \(2.297\times\) \\
80 & 0.8861 & +0.1850 & \(2.624\times\) \\
90 (\textsc{Ours}) & \textbf{0.8873} & \textbf{+0.1862} &
\(\mathbf{2.652\times}\) \\
\bottomrule
\end{tabular}
\end{table}

\subsection{Training Cost and Deployment Overhead}
\label{sec:costeval}

For the full-scale configuration, we instantiate
Eqn.~\eqref{eq:traincost} with \(T=100\) updates, probe budget
\(K=90\), 16 shifted probe angles and 16 shifted correction
angles per update, the \(\mathcal{O}_2\) objective, and \(S_{\rm p}=S_{\rm o}=1024\)
shots per setting. This gives an upper bound of
\(4.38272\times10^5\) shots per update, or
\(4.38272\times10^7\) shots for a 100-update training
run. Using the empirical \(122\)--\(264\,\mu\mathrm{s}\) per-shot
range measured across two timing configurations on \texttt{ibm\_marrakesh} and
\texttt{ibm\_fez}, this corresponds
to 53.5--115.7 seconds of projected active QPU time per update, or
1.49--3.21 hours per run\arxivnew{ (see App.~\ref{app:cost})}.
\blue{Fewer probes or shifted angles reduce this shot budget.
The QPU-specific model is reused across target circuits,
amortizing training cost across executions.}

\softpara{Deployment Overhead.}
At deployment, 90 selected probe circuits at 1024 shots each require
\(9.2160\times10^4\) shots, corresponding to 11.2--24.3 seconds of
projected active QPU time. In our experiments, per-shot active QPU
time is dominated by the repetition delay rather than circuit duration\arxivnew{ (App.~\ref{app:cost})},
so probe and target shots have similar active-QPU cost.
For \(S\) total target-circuit shots across all measurement settings,
the probe-to-target shot ratio is \(1024K/S\).
Larger target shot budgets and smaller probe budgets (Table~\ref{tab:ablation-summary}(e))
therefore reduce the relative overhead.
Our Clifford and near-Clifford fidelity evaluations use multiple
measurement settings per circuit,
increasing \(S\) and lowering this ratio.
Correction itself changes
the target circuit's scheduled duration by at most 1\% on any test
circuit.

\section{Discussion, Future Work, Conclusions}
\label{sec:discussion}

\para{Interpretation.}
Our results show that fresh, circuit-specific QPU measurements can
support a backend-specific correction policy that generalizes to unseen
circuits without per-circuit retraining. The ablations indicate that
fresh probe information, learned selection, and graph-based modeling of the circuit
structure are important.
Dynamical decoupling nevertheless remains stronger on some idle-heavy
circuits, suggesting the two address complementary regimes.

\para{Local and Direct-QPU Training.}
Local training is a viable option when QPU access is limited: it supports larger training and ablation campaigns under a fixed access budget, and may therefore yield a stronger model than a smaller direct-QPU campaign. This advantage, however, depends on the classical tractability of simulating noisy circuit responses, which can become prohibitive as circuit width grows. Direct-QPU training avoids this bottleneck. Our direct-QPU experiment establishes that live measurements can train the model, but we do not compare the two modes under matched budgets and cannot determine their relative effectiveness.

\para{Limitations.}
Our evaluation measures the net effect of correction under mixed noise and therefore cannot isolate the improvement attributable specifically to coherent-error suppression.
The method is also constrained by its finite probe library and the
correction actions and angles it can express.

\para{Future Work.}
Our results suggest a trade-off between circuit-specific probe selection
and probe reuse. Learned selection improves over random probing, while stale measurements can be harmful; future work should determine how much benefit survives when fresh probes are shared across circuits
within a hardware window, thereby characterizing the reuse window and
achievable cost amortization.
Other directions include scaling direct-QPU training, combining with dynamical decoupling, downstream error mitigation, and quantum error correction,
and improving scalability and robustness under hardware drift.

\para{Conclusion.}
We presented a measurement-guided compiler that learns a QPU-specific probe-to-correction policy from measured circuit quality, without noise-model parameters. At deployment, it uses fresh, circuit-specific probes to correct unseen circuits without retraining per circuit. Across three IBM Heron QPUs, the models reduce mean residual state infidelity by
\(1.7\times\)--\(3.0\times\)  on 32 held-out circuits per device, and achieve higher mean fidelity than dynamical decoupling and the tested \CAEC{} implementation. A separate reduced-budget experiment trains the model directly from live QPU measurements, improving fidelity on all 32 held-out test circuits.

\section*{Acknowledgments}
Generative AI tools were used to assist as editorial tools and to help develop or review supporting code. The authors verified the resulting content and take full responsibility for the work.


\clearpage
\arxivnewpart
\appendix

\section{Architecture Details}
\label{app:implementation}

\subsection{Probe Library, Placement, and Measurement Encoding}
\label{app:probe}

\para{Fixed probe library.}
The probe library and all associated metadata are fixed before the data
split and are not modified using training, validation, or test outcomes.
The library contains short probe templates with one- or two-qubit
local measurement supports. A template may also apply gates to other
mapped qubits. Each template
specifies its prepared state, ordered gate pattern, measurement basis,
local measurement support, and angle slots, including their default values and
prediction ranges. One-qubit templates use preparation-and-rotation or
repeated-gate patterns; two-qubit templates use conditional-evolution or
idle patterns on a qubit pair. Each trainable gate occurrence has a
separate angle slot; a slot is never shared across multiple occurrences.
Table~\ref{tab:probe-library} specifies a 120-candidate configuration
using seven probe-template families and their parallel placement patterns. For example, P7 applies \(R_{ZZ}\) gates to active pairs and then
measures \(X\) or \(Y\) on idle spectator qubits. The active pairs are
part of the probe circuit, even though the local results come from the
spectator qubits.

\begin{table*}[t]
    \centering
    \caption{A 120-candidate configuration from seven probe-template families. Each candidate is one complete parallel circuit-and-measurement setting. Counts enumerate the listed repetition counts, preparation branches, measurement bases, and placement groups, not individual qubits within a group.}
    \label{tab:probe-library}
    \small
    \setlength{\tabcolsep}{2.5pt}
    \renewcommand{\arraystretch}{1.15}
    \begin{tabular}{@{}P{0.137\textwidth}P{0.085\textwidth}P{0.164\textwidth}P{0.165\textwidth}P{0.089\textwidth}P{0.085\textwidth}P{0.145\textwidth}P{0.05\textwidth}@{}}
        \toprule
        Family & {Measured qubit(s)} & Preparation & Gate pattern after preparation &
        Measured bases & Repetitions $k$ & Parallel placement & Count \\
        \midrule
        P1: Repeated $R_X$ & {Qubit $q$} & None &
        $[R_X^q(\pi/2)]^k$ & $X,Y,Z$ on $q$ & $1,2,4,8,16$ & {Apply the pattern simultaneously on mapped qubits.} & 15 \\
        \addlinespace
        P2: Idle Ramsey & {Qubit $q$} & $R_X^q(\pi/2)$ &
        $k$ idle layers & $X,Y,Z$ on $q$ & $4,16,64$ & {Apply the pattern simultaneously on mapped qubits.} & 9 \\
        \addlinespace
        P3: Target-side gate Ramsey & Connected pair $(a,b)$ & $R_X^a(c\pi)$, $R_X^b(\pi/2)$ &
        $[R_{ZZ}^{a,b}(\pi/2)]^k$ & $ZX,ZY,ZZ$ & $1,4,8$ & Two alternating sets of disjoint edges. & 36 \\
        \addlinespace
        P4: Conditional idle Ramsey & Connected pair $(a,b)$ & $R_X^a(c\pi)$, $R_X^b(\pi/2)$ &
        $k$ idle layers & $ZX,ZY$ & $16$ & Two alternating sets of disjoint edges. & 8 \\
        \addlinespace
        P5: Control-side gate Ramsey & Connected pair $(a,b)$ & $R_X^a(\pi/2)$, $R_X^b(c\pi)$ &
        $[R_{ZZ}^{a,b}(\pi/2)]^k$ & $XZ,YZ$ & $1,4,8$ & Two alternating sets of disjoint edges. & 24 \\
        \addlinespace
        P6: Next-nearest-neighbor idle Ramsey & Separated pair $(a,b)$ & $R_X^a(\pi/2)$, $R_X^b(c\pi)$ &
        $k$ idle layers & $XZ,YZ$ & $16$ & Pairs two edges apart on the line; four sets of nonoverlapping pairs. & 16 \\
        \addlinespace
        P7: Spectator gate Ramsey & {Idle qubit $s$} & $R_X^s(\pi/2)$ on each inactive qubit $s$ &
        $k$ parallel layers of $R_{ZZ}(\pi/2)$ on active pairs & $X,Y$ on $s$ & $4,8$ & Three sets of active edges, with their start indices spaced by three. & 12 \\
        \midrule
        \multicolumn{7}{l}{Total} & 120 \\
        \bottomrule
    \end{tabular}
    \par\smallskip
    \begin{minipage}{\textwidth}
    \footnotesize
    All qubits start in $|0\rangle$. In conditional preparations, $c\in\{0,1\}$ and $R_X(c\pi)$ is omitted when $c=0$. Pair bases follow the order $(a,b)$; unlisted qubits are measured in $Z$. One idle layer lasts $464$\,ns in this reference implementation. {The measured qubit(s) identify the local outcomes used by a diagnostic; a parallel reference circuit may also operate on other qubits.}
    Within a placement group, all diagnostic units share the same
    $k$, preparation branch $c$ where applicable, and measurement-basis
    choice. Different units are not independently combined into additional
    candidates. Listed rotation angles are defaults; continuous angle
    predictions do not add candidates to the count.
    \textcolor{revisionpink}{A barrier is inserted after each probe layer before transpilation to prevent cancellation across repeated-gate layers.}
    \end{minipage}
\end{table*}

\para{Candidate placement and selection.}
For a mapped target circuit \(C\), a candidate is one complete
parallel probe setting. It specifies a template family, repetition count,
preparation branch where applicable, measurement basis, and placement
group on the mapped physical qubits. One candidate can therefore provide
local results for several qubits or qubit pairs. The model predicts the
candidate's designated trainable angles.

To define the placement groups, label positions along the mapped
11-qubit line \(0,\ldots,10\). P1 and P2 use all qubits. P3--P5 use pairs
\((a,a+1)\), grouped by \(a\bmod 2\). P6 uses pairs \((a,a+2)\), grouped
by \(a\bmod 4\). P7 uses active pairs \((a,a+1)\), grouped by \(a\bmod 3\),
and measures every qubit outside those active pairs. Pair roles follow
the listed order; reverse assignments are not an additional enumeration
in this configuration.

We retain only candidates whose complete probe circuits can be compiled on the assigned physical qubits.
Combining the listed choices within each family gives
\(15+9+36+8+24+16+12=120\) settings. This counts complete settings,
not their local measurement records. The pool is fixed before training
without using measured outcomes. In the default configuration, the
selector chooses exactly \(K_C=90\) distinct candidates from this pool;
the selected subset may differ between target circuits.

Each selected candidate is executed as a separate circuit. Candidate
supports may therefore overlap without invalidating the selected set or
requiring graph coloring. A backend job may batch these executions, but
each returned count table remains associated with its candidate
identifier.
Thus, \(K_C\) counts executed probe settings, even when a setting
provides several local measurement records.

\para{Probe-angle parameterization.}
Before training, every instantiated angle slot is classified as fixed or
eligible for continuous optimization using a conservative static check.
An eligible slot must control exactly one rotation
\[
U_P(\beta)=\exp(-i\beta P/2), \qquad P^2=I,
\]
and symbolic compilation must preserve the parameterized operation
sequence under subsequent numerical binding. All three bindings
must also be supported by the hardware. A parameter retained as a native
fractional \(R_{ZZ}\) cannot meet this two-term binding condition:
its supported interval is \(0<\theta\leq\pi/2\), whereas the two
standard shifted angles differ by \(\pi\). These conditions permit
the standard two-term parameter-shift rule in
Equation~\eqref{eq:psjacobian} to be applied to the compiled circuit.
A slot that fails the check uses its template's predeclared default
angle and is excluded from continuous updates. This classification uses
no training, validation, or test outcomes and is conservative: failure
does not imply that the slot could not be optimized using a more general
gradient estimator.

The angle head emits \(\mathbf{v}_\tau\in\mathbb{R}^{16}\),
with capacity \(B=16\) per candidate. Presence and eligibility masks
identify each template's absent, fixed, and trainable slots.
This per-candidate capacity is separate from the number of angles
selected for gradient measurements in one update.
For the full-scale configuration, we fix the slot
mapping before training.
After excluding gates that prepare a partner in \(|0\rangle\) or
\(|1\rangle\) and measurement-basis rotations, we list the eligible
rotation occurrences by circuit layer and, within each layer, by ordered
qubit indices. We retain all occurrences if there are at most 16.
Otherwise, we select 16 evenly spaced indices from the first to the
last entry, rounding each index down. Each selected occurrence maps to
one angle output in list order. All other gates retain their default
angles, and unused output slots are masked. For the specified learnable-probe configuration, all eligible slots
use \(\beta_{\tau,r}^{\min}=-\pi\) and
\(\beta_{\tau,r}^{\max}=\pi\), in radians.
The angle head is initialized to output
\(v_{\tau,r}=\operatorname{arctanh}(\beta_{\tau,r}^{0}/\pi)\),
where \(\beta_{\tau,r}^{0}\) is the template default angle, so that the
initial predicted angles equal their defaults.
For an eligible slot \(r\) with prediction interval
\([\beta_{\tau,r}^{\min},\beta_{\tau,r}^{\max}]\), the unshifted circuit
angle is
\begin{equation}
\beta_{\tau,r}
=
\frac{\beta_{\tau,r}^{\max}+\beta_{\tau,r}^{\min}}{2}
+
\frac{\beta_{\tau,r}^{\max}-\beta_{\tau,r}^{\min}}{2}
\tanh v_{\tau,r}.
\label{eq:probe-angle-map}
\end{equation}
An ineligible declared slot uses its fixed default value, while an
absent coordinate is zero-padded. The resulting length-\(B\) angle
vector and both masks are supplied to the measurement encoder. Only
eligible coordinates depend on the angle head and receive
parameter-shift updates.

For each eligible slot, the parameterized circuit is compiled once.
The values
\(\beta_{\tau,r}\), \(\beta_{\tau,r}+\pi/2\), and
\(\beta_{\tau,r}-\pi/2\) are bound to the same compiled structure
without recompilation. Equation~\eqref{eq:probe-angle-map} bounds only
the selector's unshifted prediction; the shifted values need not lie
within that interval. This does not relax the hardware angle limits or extend the
two-term protocol to ineligible native gates.

\para{Measurement encoding.}
A selected candidate \(k\) returns one count table. For each
declared local measurement support \(Q\), we marginalize that same table
to obtain \(n_{k,Q}(b)\), the count of local bit string \(b\). We normalize
each local table as
\begin{equation}
S_k=\sum_b n_{k,Q}(b),
\qquad
\widehat{p}_{k,Q}(b)=\frac{n_{k,Q}(b)}{S_k}.
\label{eq:probe-count-normalization}
\end{equation}
All local records from candidate \(k\) use the same \(S_k\) shots;
extracting additional marginals requires no extra circuit executions.
The normalized probability vector has length two for a one-qubit
measurement support and four for a two-qubit measurement support.

\dimrevision{The 291/340-dimensional correction implementation uses a
fixed measurement-feature extractor. Measurements are organized by probe
setting and physical support. Measured expectation values and fixed
derived statistics, including phase and contrast summaries, form a
41-dimensional vector $\mathbf{p}_q$ for each mapped qubit and a
72-dimensional vector $\mathbf{p}_e$ for each neighboring pair.}

\dimrevision{We compute the means and population standard deviations
of these vectors separately over qubits and pairs, and concatenate them:
\[
\mathbf{g}=\bigl[
\operatorname{mean}_q\mathbf{p}_q\,\Vert\,
\operatorname{std}_q\mathbf{p}_q\,\Vert\,
\operatorname{mean}_e\mathbf{p}_e\,\Vert\,
\operatorname{std}_e\mathbf{p}_e
\bigr].
\]
This global summary has $2(41+72)=226$ entries. Each correction
location receives its corresponding local vector and the same global
summary. Feature extraction and pooling introduce no trainable weights;
the correction network learns the subsequent input projections.
This fixed-feature correction interface is distinct from the selector
architecture specified in Appendix~\ref{app:selector}.}

\subsection{Probe Selector}
\label{app:selector}

\begin{figure}
\centering
\includegraphics[width=\columnwidth]{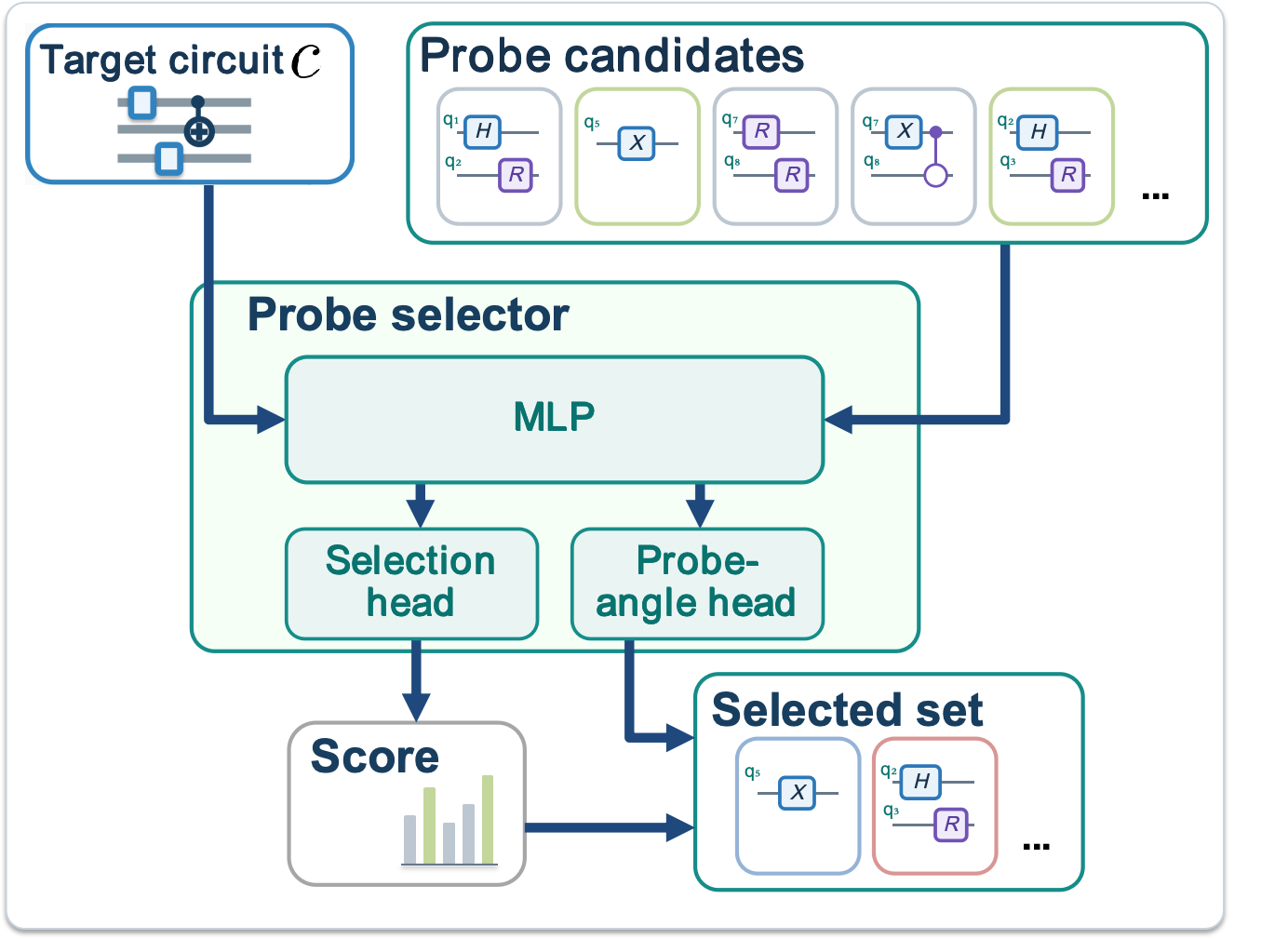}
\caption{Circuit-specific Probe Selection. A multilayer
perceptron (MLP) scores each candidate and predicts its angles.}
\Description{
The target circuit and a set of candidate probe circuits enter a shared
multilayer perceptron. For each candidate, the MLP produces a scalar
selection score and predicted continuous probe angles through separate
output heads. The scores rank the candidates, and the highest-scoring
distinct candidates form the selected probe set.
}
\label{fig:probe-selection}
\end{figure}

The Probe Selector (see Fig.~\ref{fig:probe-selection})
uses a 132-dimensional circuit summary: the means and
population standard deviations of the 24 one-qubit and 42 two-qubit
circuit features in Table~\ref{tab:circuit-features}, computed separately
by node type. An empty node-type pool contributes zero means
and standard deviations. Each of the 120 complete probe settings has a
fixed candidate index identifying its template family, repetition count,
preparation branch, measurement basis, and placement group. We encode
this index as a 120-dimensional one-hot vector and concatenate it with
the circuit summary, giving 252 input features. The index-to-setting
mapping is fixed before training and retained at deployment for a given
backend configuration. The shared MLP
in Table~\ref{tab:learned-architecture} uses SiLU hidden layers, a
linear score head, and the angle mapping in
Equation~\eqref{eq:probe-angle-map}.

\begin{table}[t]
\centering
\caption{\dimrevision{Specified selector and reference correction
implementation. Parameter counts include biases, including fixed entries.}}
\label{tab:learned-architecture}
\footnotesize
\setlength{\tabcolsep}{3pt}
\begin{tabular}{@{}p{0.25\columnwidth}p{0.49\columnwidth}r@{}}
\toprule
Component & Structure & Parameters \\
\midrule
\dimrevision{Specified selector} & \(252\to32\to32\); heads: 1, 16 & 9,713 \\
\dimrevision{Probe features} & \dimrevision{Fixed 41/72 local features; 226 global features} & \dimrevision{0} \\
Correction GNN & \dimrevision{\(291/340\to32\); two message-passing layers and action/angle heads} & \dimrevision{25,406} \\
\bottomrule
\end{tabular}
\end{table}

\subsection{Correction GNN}
\label{app:gnn}

The circuit features describe a correction location and its surrounding
target-circuit operations; they do not include probe measurements or
hidden noise parameters. The 24/42 dimensions follow the feature layout in Table~\ref{tab:circuit-features}.
\dimrevision{A one-qubit node combines 24 circuit features, 41 local
probe features, and 226 global probe features, giving 291 inputs.
A two-qubit node combines 42 circuit features, 72 local probe features,
and the same 226-dimensional global summary, giving 340 inputs.}
Type-specific input projections map both to width 32 for shared message passing.

\begin{table}[t]

\centering
\caption{Circuit-feature dimensions. Probe features are counted separately.}
\label{tab:circuit-features}
\footnotesize
\setlength{\tabcolsep}{3pt}
\begin{tabular}{@{}p{0.67\columnwidth}rr@{}}
\toprule
Feature block & One-qubit & Two-qubit \\
\midrule
Location and \textsc{Fuse} information & 6 & 4 \\
Gate context in the preceding and following layers & 14 & 34 \\
Timing and active-support information & 4 & 4 \\
\midrule
Total & 24 & 42 \\
\bottomrule
\end{tabular}
\end{table}

The location block contains the normalized layer-gap and qubit indices
and a \textsc{Fuse}-availability flag. A one-qubit location also includes
three indicators for the compatible gate's \(X\), \(Y\), or \(Z\) axis.
These indicators are zero when \textsc{Fuse} is unavailable.
For each adjacent layer, a one-qubit context uses seven entries: the
fractions of \(R_X\), \(R_Y\), \(R_Z\), and \(R_{ZZ}\) operations,
the operation count divided by two and capped at one, and the mean sine and cosine of their
angles. A two-qubit context includes these entries for both endpoints,
plus the presence, sine, and cosine of an \(R_{ZZ}\) operation on that
pair, giving 17 entries per layer. Missing layer contexts are zero-filled.

The four additional entries in the reference layout are the idle-duration
multiplier divided by 8, total scheduled duration divided by \(4096\,dt\),
active-qubit count divided by mapped-qubit count, and a flag indicating
whether the location belongs to the active circuit support. Here, \(dt\)
is the backend timing unit. These entries describe the circuit and its
schedule, not measured error rates.

Each input encoder is a linear projection followed by SiLU. We then
apply two residual message-passing layers. The temporal and
single-/two-qubit interaction edges are bidirectional and combined
into one graph. Each node aggregates the mean of its neighbors'
representations, including its own representation:
\[
\mathbf{m}_i^{(\ell)}
=
\frac{
\mathbf{h}_i^{(\ell)}
+\sum_{j\in\mathcal{N}(i)}\mathbf{h}_j^{(\ell)}
}{|\mathcal{N}(i)|+1},
\]
where \(\mathcal{N}(i)\) excludes node \(i\) itself. The update is
\[
\begin{aligned}
\mathbf{h}_i^{(\ell+1)}
&=\mathbf{h}_i^{(\ell)}\\
&\quad+\operatorname{SiLU}\!\left(
W^{(\ell)}[\mathbf{h}_i^{(\ell)}\Vert\mathbf{m}_i^{(\ell)}]
+\mathbf{b}^{(\ell)}\right),
\end{aligned}
\]
for \(\ell=0,1\), where \(\Vert\) denotes concatenation and
\(\operatorname{SiLU}(x)=x\,\operatorname{sigmoid}(x)\).
Each layer has its own parameters, shared across all nodes; the two
edge types do not use separate transformations.

The neighborhood mean has the same width regardless of how many
neighbors a node has. The update combines this mean with the node's
current representation and adds the learned change through the residual
connection. The first layer exchanges information between directly
connected nodes; the second uses their updated representations, allowing
information to pass across two graph edges. For example, a one-qubit
location can receive information from a pair location and, through that
pair, from the one-qubit location at its other endpoint. This adds
neighboring circuit context to the local and globally pooled probe
information already present in the inputs.

Type-specific output heads operate on the resulting node embeddings.
The one-qubit action head produces five logits: \textsc{Off},
\textsc{Fuse}, and the three \textsc{Insert} axes \(X\), \(Y\), and
\(Z\). The two-qubit action head produces eleven logits:
\textsc{Off}, \textsc{Fuse}, and the nine \textsc{Insert} axes
\(P\otimes Q\), where \(P,Q\in\{X,Y,Z\}\). A corresponding angle head
predicts one angle for each non-\textsc{Off} action. Actions that are
illegal at a particular location---including an unsupported
\textsc{Insert} axis or an incompatible \textsc{Fuse}---are masked
before sampling during training and before taking the argmax at
inference.

The action logits express preferences among the available
correction choices; they are not estimates of physical error parameters.
The action and angle heads therefore have complementary roles: one
chooses the operation, and the other supplies its signed angle.
At each location, only the angle associated with the selected
non-\textsc{Off} action is used to construct the corrected circuit. Predicting angles for several
options does not cause all of those options to be executed.

All correction angles are generated by a scaled hyperbolic tangent and
lie in \([-0.7,0.7]\,\mathrm{rad}\). This interval bounds only the
unshifted model prediction. Before training, an angle is made eligible
for the two-term parameter-shift update only if the same static
generator and fixed-compiled-structure conditions used for probe angles
are satisfied. The direct-QPU implementation treats native
fractional \(R_{ZZ}\) correction angles separately, using the in-range
rule in Appendix~\ref{app:traininglimits}.

All linear layers include biases.
\dimrevision{The 291/340-input correction GNN has 25,406 parameters:
20,256 in its input projections, 4,160 in its two message-passing
layers, and 990 in its action and angle heads. The 16 action-head
biases are fixed in this reference implementation, leaving 25,390
trainable parameters. The fixed probe-feature extractor adds no
trainable parameters. The probe selector contains 9,713 parameters,
bringing the total parameter count of the architecture specified in
Table~\ref{tab:learned-architecture} to 35,119, including the 16 fixed
action-head biases. For fixed input dimensions, the
correction-network parameter count does not depend on the number of
probe candidates or correction locations.}

\subsection{MLP and Transformer Ablation Configurations}
\label{app:ablation-architectures}

Table~\ref{tab:ablation-architectures} gives the configurations of
the node-wise MLP and Transformer in Section~\ref{sec:model-ablation}.
Both replace the correction GNN.
\dimrevision{All three architectures use the same 291-dimensional
one-qubit and 340-dimensional two-qubit node features defined above.}
Each uses separate linear input projections to its hidden width,
followed by SiLU, and type-specific action and
angle output heads. Parameter totals include the input projections,
all blocks, output heads, and biases, including the 16 fixed
action-head biases.

\begin{table}[t]
\centering
\caption{Correction-model ablation configurations. FFN is the
intermediate feed-forward width within each block.}
\label{tab:ablation-architectures}
\footnotesize
\setlength{\tabcolsep}{3pt}
\begin{tabular}{@{}lrrrrr@{}}
\toprule
Model & Hidden & Blocks & Heads & FFN & Parameters \\
\midrule
\dimrevision{GNN} & \dimrevision{32} & \dimrevision{2} & \dimrevision{---} & \dimrevision{---} & \dimrevision{25,406} \\
MLP & 28 & 2 & --- & 56 & 25,146 \\
Transformer & 20 & 2 & 4 & 80 & 23,410 \\
\bottomrule
\end{tabular}
\end{table}

The MLP applies each block independently to every node, without
message passing. Each block contains two linear layers with SiLU
between them, a residual connection, and layer normalization after
the residual addition. The Transformer uses sparse attention along
the circuit-action graph, followed by a two-linear-layer GELU
feed-forward sublayer. Both the attention and feed-forward sublayers
use residual connections followed by layer normalization.
All three ablation models share the same input features,
and their different hidden widths and computational blocks result
in different correction-network parameter counts.

\section{Training Estimators and Sampling}
\label{app:training-estimators}

\subsection{Optional grouping of correction shifts}
\label{app:grouping}

In the experiments reported in this paper, parameter-shift
gradients are measured using individual-angle shifts: one selected angle
is shifted at a time, with the other angles held fixed. The QPU cost
projection in Equation~\eqref{eq:traincost} also counts individual angles.
Grouping is neither used in these experiments nor assumed in that
projection; we discuss it only as an optional way to reduce QPU
measurement cost in future implementations.

For correction-angle gradients, the idea is to let several
angles share shifted circuit executions. Our training objective uses
local observables, and a correction angle may affect only a subset of
them. If the angles in a group affect disjoint subsets, each relevant
observable depends on at most one grouped angle. Provided that the
parameter-shift assumptions continue to hold, a shared pair of shifted
executions can then supply the measurements needed for the separate
angle derivatives. This reuses measurement data across derivative
estimates; it does not replace the individual derivatives with a single
joint search direction or change the training objective.

The required separation concerns the measured responses, not
just the physical positions of the gates. Angles on different qubits
may affect the same observable through later entangling gates, and
hardware crosstalk may couple regions that appear separate in the
compiled circuit. Circuit structure alone therefore does not guarantee
that a proposed grouping is valid during noisy execution. Any use of
grouping would need comparison against individual shifts under the
relevant hardware conditions, adding validation cost. If the required
conditions are not supported, the angles should remain individually
shifted.

When valid, grouping can reduce the number of auxiliary circuit
executions and their associated shots for the same set of selected
angles. It is distinct from coordinate subsampling, which reduces cost
by measuring gradients for fewer angles in an update. The possible
savings depend on circuit structure, the measured observables, and
hardware behavior; overlapping responses or validation overhead may
leave little benefit. We do not claim measured savings from grouping,
and none of the reported results or cost estimates relies on it.

\subsection{Discrete sampling distributions}
\label{app:discrete}

At training update \(t\), the probe selector draws \(K_C\) distinct
candidates sequentially without replacement. Let \(\mathcal{R}_k\)
denote the candidates remaining before draw \(k\), \(T_t\) the sampling
temperature, and \(\epsilon_t\) the exploration probability. Across the training updates, \(\epsilon_t\) decreases
geometrically from 0.20 at the first update to 0.02 at the last, while
\(T_t\) decreases linearly from 1.0 to 0.5 over the same updates.
For
\(\tau_k\in\mathcal{R}_k\),
\begin{equation}
\begin{aligned}
q_{\phi,k}(\tau_k\mid\tau_{<k},C)
={}&(1-\epsilon_t)
\frac{\exp\!\left(u_\phi(\tau_k,C)/T_t\right)}
{\sum_{\tau\in\mathcal{R}_k}
 \exp\!\left(u_\phi(\tau,C)/T_t\right)}
+\frac{\epsilon_t}{|\mathcal{R}_k|},\\
q_\phi(J\mid C)
={}&\prod_{k=1}^{K_C}
q_{\phi,k}(\tau_k\mid\tau_{<k},C).
\end{aligned}
\label{eq:probesampling}
\end{equation}
After each draw, the selected candidate is removed from
\(\mathcal{R}_k\). The ordered tuple
\(J=(\tau_1,\ldots,\tau_{K_C})\) is used to compute its log
probability. The selected probe circuits are executed in a fixed
canonical order, and the measurement encoder treats their results as a
set.

After receiving the probe measurements \(\mathbf{y}_C\), correction
node \(i\) forms a distribution over its legal actions. Let
\(\pi^0_{\psi,i}\) denote the temperature-scaled softmax after illegal
actions have been masked. We sample from
\begin{equation}
\begin{aligned}
\pi_{\psi,i}(c\mid C,\mathbf{y}_C)
={}&\left(1-\frac{\epsilon_t}{N}\right)
\pi^0_{\psi,i}(c\mid C,\mathbf{y}_C)
+\frac{\epsilon_t}{N|\mathcal{A}_i(C)|},\\
\pi_\psi(\mathbf{z}\mid C,\mathbf{y}_C)
={}&\prod_{i=1}^{N}
\pi_{\psi,i}(z_i\mid C,\mathbf{y}_C).
\end{aligned}
\label{eq:correctionsampling}
\end{equation}
The \(1/N\) factor keeps the total uniform-exploration mass bounded as
the correction graph grows. The product form is only a sampling
factorization: all selected actions are compiled into and evaluated as
one corrected circuit, so their physical effects may interact.

Equation~\eqref{eq:discrete-loss} gives the score-function loss. The
implemented objective additionally includes an entropy bonus for both
discrete components. The probe term \(H_{\rm probe}\)
is the mean conditional entropy over the \(K_C\) sequential draws.
For the correction term \(H_{\rm corr}\), we first average entropy
separately over one-qubit nodes and two-qubit nodes, then take the
equally weighted mean of these two averages. Each entropy uses natural
logarithms and the actual sampling probabilities, including the
exploration mixture; it is not divided by the logarithm of the number
of choices. The regularized discrete loss is
\(\mathcal{L}_{\rm disc}-10^{-3}(H_{\rm probe}+H_{\rm corr})\).
This term is computed classically and
requires no additional QPU executions.

\subsection{Finite-shot continuous updates and coordinate subsampling}
\label{app:traininglimits}

Equation~\eqref{eq:psjacobian} gives an exact derivative of an
expectation when the shifted angle occurs in a fixed compiled structure
with the required generator and frequency response. With finite shots,
each expectation or outcome probability is replaced by an independently
sampled estimate. For a correction angle, this produces the standard
finite-shot parameter-shift estimator.
Angle-dependent noise can violate the frequency-response assumptions
required by the stated exact parameter-shift rule.

\textbf{Native \(R_{ZZ}\) hardware exception.}
For native fractional \(R_{ZZ}\) correction angles, the direct-QPU
implementation uses an in-range three-point trigonometric estimator,
not the \(\pm\pi/2\) bindings in Equation~\eqref{eq:psjacobian}.
Let \(t_0\) be the total gate angle after fusion. The unshifted circuit
and two reference circuits use angles \(t_j\) with the same sign and
\(0<|t_j|<\pi/2\). For an expectation \(F\), the derivative estimate is
\[
\begin{aligned}
\widehat{F'}(t_0)&=\sum_{j=0}^{2}w_j\widehat{F}(t_j),\\
\sum_{j=0}^{2}w_j
\begin{pmatrix}1\\\cos t_j\\\sin t_j\end{pmatrix}
&=\begin{pmatrix}0\\-\sin t_0\\\cos t_0\end{pmatrix}.
\end{aligned}
\]
The two reference magnitudes are chosen from
\(\{0.06,\pi/6,\\\pi/3,\pi/2-0.06\}\) radians, minimizing
\(\|\mathbf{w}\|_2\) over nonsingular choices. Each numerical reference
circuit is compiled separately using the same settings, with folding
performed before submission; the compile-once binding statement does
not apply to this path. Exactness requires a response of the form
\(F(t)=a+b\cos t+c\sin t\); angle-dependent hardware noise or changes
in compilation can violate this assumption. This correction-angle
exception does not establish a learned native-\(R_{ZZ}\) probe-angle
implementation.

For a probe angle, the sampled outcome frequencies subsequently pass
through the nonlinear measurement encoder and correction GNN.
Substituting the measured frequencies and their parameter-shift
estimates into Equation~\eqref{eq:probechain} gives a finite-shot
plug-in gradient. Because of the nonlinear classical maps, this is not
generally an unbiased estimator of the gradient of the expected
finite-shot loss, but, under these assumptions, it converges to the
exact-probability chain rule as the probability estimates become accurate. Positive-shift,
negative-shift, and unshifted evaluations use independent shot samples.
The shot-count ablation in Section~\ref{sec:trainingvalidation}
measures end-to-end sensitivity to the shot budget.

The number of individually shifted angles depends on the
experiment and circuit. To limit measurement cost, an update may use a
subset of the eligible angles. For either probe or correction angles,
let \(M\) be the number of eligible coordinates and \(m\leq M\) the
number selected. If \(0<m<M\) coordinates are sampled uniformly without
replacement, multiplying their summed gradient contribution by \(M/m\)
preserves the full coordinate sum in expectation over coordinate
sampling, conditional on the finite-shot gradient estimates. When all
\(M\) coordinates are used, no rescaling is needed.

For a cap \(c\), we select \(m=\min\{c,M\}\) angles; none are
shifted when \(M=0\). The cost projection in
Section~\ref{sec:costeval} uses separate caps of 16 for probe angles and
correction angles, with each selected angle shifted individually.

In Appendix~\ref{app:grouping}, we describe an optional
shift-execution-sharing method for reducing correction-gradient measurement cost.

\section{Experimental Methodology Details}

\subsection{Circuit Generators, Depth, and Compilation}
\label{app:circuit-generation}

All generator randomness is drawn from the recorded per-instance seed
before any circuit is submitted to a simulator or QPU. Table~\ref{tab:generator-config}
summarizes the four generators used for the full-scale training and validation
sets. The restrictions in the middle column are construction invariants, not
post hoc tests based on measured fidelity.

\begin{table*}[t]
\centering
\caption{Generator configuration for the four classically tractable training
families. Uniform distributions are denoted by $\mathcal{U}$; all angles are
in radians.}
\label{tab:generator-config}
\footnotesize
\setlength{\tabcolsep}{3pt}
\renewcommand{\arraystretch}{1.12}
\begin{tabular}{@{}P{0.12\textwidth}P{0.43\textwidth}P{0.39\textwidth}@{}}
\toprule
Family & Construction and tractability restriction & Sampled gates and parameters \\
\midrule
Bounded-bond MPS
& Each block applies one-qubit rotations across the register and entangles only
one fixed, disjoint even- or odd-edge matching of the line. The resulting state remains a product
of one- and two-qubit factors, and hence has Schmidt rank at most two across
every cut.
& The matching parity is sampled once per circuit. Each one-qubit slot samples
an axis uniformly from $\{X,Y,Z\}$ and an angle from
$\mathcal{U}[-\pi,\pi]$; each matched pair receives
$R_{ZZ}(\theta)$ with $\theta\sim\mathcal{U}[-1.2,1.2]$. \\
\addlinespace[2pt]
Bounded near-Clifford
& Each block applies gates across the register. All two-qubit rotations and all
but at most four one-qubit rotations are Clifford. Entanglers use one fixed,
disjoint even- or odd-edge matching.
& A one-qubit axis is uniform in $\{X,Y,Z\}$ and a Clifford angle is uniform
in $\{-\pi,-\pi/2,\pi/2,\pi\}$. A budget
$b\sim\mathcal{U}\{1,2,3,4\}$ is sampled; while it remains, an eligible
one-qubit slot is replaced with probability $0.2$ by an angle from
$\mathcal{U}[-\pi,\pi]$, so the realized non-Clifford count is at most four.
Matched pairs use $R_{ZZ}(\pm\pi/2)$ with equal probability. \\
\addlinespace[2pt]
Anchor
& The generator applies a random circuit $U$ followed by its exact inverse
$U^\dagger$, and then prepares a GHZ-type anchor using an $H$ and a
nearest-neighbor CNOT chain. This construction retains random intermediate
gates and depths while providing an analytically known output target.
& The anchor location is sampled uniformly over the allowed contiguous
placements. Within $U$, one-qubit axes and angles follow the MPS distributions above;
the even/odd matching is resampled per block and
$\theta_{ZZ}\sim\mathcal{U}[-1.2,1.2]$. The inverse reuses the sampled gates
in reverse order with negated rotation angles. \\
\addlinespace[2pt]
Trotter
& First-order product-formula circuits for the open-chain transverse-field
Ising model
$H=J\sum_{\langle q,q+1\rangle}Z_qZ_{q+1}+h\sum_qX_q$.
One step applies $R_X(2h\Delta t)$ on every qubit, followed by
$R_{ZZ}(2J\Delta t)$ on the even and odd edge matchings.
& The parameters are sampled once per circuit as
$h\sim\mathcal{U}[0.3,0.9]$, $J\sim\mathcal{U}[0.2,0.6]$, and
$\Delta t\sim\mathcal{U}[0.15,0.5]$, and are then held fixed across all
Trotter steps. \\
\bottomrule
\end{tabular}
\end{table*}

The number of sampled macro-blocks is uniform over the integers in
$[6,45]$ for the MPS, near-Clifford, and Trotter families and in $[6,24]$
for anchors. These fixed structural ranges produce the moderate-depth regime
used in our experiments. To include idle structure without changing the ideal target, after each block the
generator appends one to three explicit idle layers with probability $0.4$.
For a given circuit, one idle layer lasts $116m\,dt$, where
$m$ is sampled uniformly from $\{1,4,16\}$ once. The realized corpus contains
25 training instances per family \arxivnew{and 10 validation circuits in total}, whose generated logical
depths fall in the range 24--160. We do not append padding after generation to
force a reported depth, and no noisy score, model output, or hardware outcome
enters circuit generation.

\noindent\textbf{Depth convention.}
Unless a depth is explicitly identified as \emph{compiled} or \emph{native},
the depths reported in this paper are pre-transpilation logical dependency
depths computed after circuit construction. Barrier instructions are excluded
and explicit delay instructions are included. Thus, 24--160 describes the
depth range of the realized logical circuits and should not be interpreted as
a post-compilation native-depth range.

\noindent\textbf{Compilation and scheduling.}
Each logical circuit is compiled against the recorded backend target for its
fixed 11-qubit physical line, with that line supplied as the initial layout.
The archived pipeline uses Qiskit optimization level 3 with IBM dynamic/fractional translation, and the IBM \texttt{FoldRzzAngle} lowering
pass after optimization. We then apply an as-late-as-possible (ALAP)
scheduling analysis. Angle folding acts on numerical gate
angles before submission; it does not make out-of-range runtime
bindings of symbolic native \(R_{ZZ}\) parameters executable.

\subsection{Hardware-derived Local Training Simulator}
\label{app:local-simulator}

Each local response profile describes one backend and one mapped 11-qubit region at one characterization time. We construct it from dedicated hardware measurements and the corresponding provider calibration snapshot. These measurements are separate from the probes selected by the learned model for each target circuit. Table~\ref{tab:simulator-inputs} summarizes the retained quantities, their sources, and their uses in the simulator.

\begin{table}[t]
\centering
\caption{Hardware-derived quantities used by the local training simulator.}
\label{tab:simulator-inputs}
\footnotesize
\setlength{\tabcolsep}{3pt}
\renewcommand{\arraystretch}{1.1}

\begin{tabular}{@{}P{0.28\columnwidth}P{0.31\columnwidth}P{0.35\columnwidth}@{}}
\toprule
Quantity & Source & Use in simulation \\
\midrule
One-qubit residual rotations
    & Repeated-gate and Ramsey measurements
    & Residual coherent rotations at the corresponding gates \\
\addlinespace[2pt]
CZ and spectator phases
    & Conditional repeated-gate Ramsey measurements
    & Controlled-phase and local \(Z\) rotations at CZ gates \\
\addlinespace[2pt]
Detuning
    & Ramsey measurements
    & Phase evolution over the compiled timing \\
\addlinespace[2pt]
Static \(ZZ\)
    & Partner-state Ramsey measurements
    & Joint phase evolution on characterized qubit pairs \\
\addlinespace[2pt]
\(T_1\) and \(T_2\)
    & Measured \(T_1\) with provider fallback; provider \(T_2\)
    & Relaxation and dephasing over the compiled timing \\
\addlinespace[2pt]
Native-gate error rates and durations
    & Characterization record and matching provider snapshot
    & Stochastic gate-error strength and operation timing \\
\bottomrule
\end{tabular}
\end{table}

\noindent\textbf{Implementation and timing.}
We implement the simulator in PyTorch (version 2.11.0 with CUDA 12.8), evolving an ensemble of noisy statevectors using randomly sampled noise events. Training uses six noise trajectories per circuit evaluation, resampled at every update. Validation and final local evaluation use 64 and 256 trajectories, respectively.

The simulator supports native \(R_X\) and \(R_{ZZ}\) operations. For each submitted circuit, the compiled mapping and schedule determine the qubits, gate order, and durations. We divide time at each operation's start, midpoint, and end. Between these times, the simulator applies coherent phase evolution, pure dephasing, and amplitude damping, in that order. At an operation's midpoint, it applies the ideal gate, its gate-specific coherent error, and its stochastic gate channel. Gates with the same midpoint follow their compiled order.

\noindent\textbf{Measured coherent parameters.}
Repeated-gate phase slopes give the signed one-qubit residual \(\delta_q\). The partner-\(|0\rangle\) idle-Ramsey branch supplies detuning \(f_q\) in Hz; the terminal qubit without an outgoing Ramsey branch uses the nearest measured branch. For a characterized pair, let \(\Delta f_{ij}\) be the partner-\(|1\rangle\) frequency minus the partner-\(|0\rangle\) frequency. The stored static coupling is \(\zeta_{ij}=-\Delta f_{ij}/2\). During an interval \(\tau\), each pair contributes \(R_{ZZ}(2\pi\zeta_{ij}\tau)\) and \(R_Z(-2\pi\zeta_{ij}\tau)\) on both endpoints. These accompanying single-qubit terms preserve the measured partner-\(|0\rangle\) detuning reference. An additional \(R_Z(2\pi f_q\tau)\) acts when qubit \(q\) is not executing a finite-duration operation.

An \(\mathrm{SX}\) or \(X\) gate receives a residual \(R_X(\delta_q)\). For native \(R_X(\alpha)\), we approximate this residual by \(R_X(\delta_q\alpha/(\pi/2))\). For CZ on \((i,j)\), the characterization prepares qubit \(i\) in \(|0\rangle\) or \(|1\rangle\) and measures phase slopes \(s_0,s_1\) per repetition on qubit \(j\). Here, \(s_0,s_1\) denote residual phase slopes relative to ideal CZ evolution. Let \(z_{\rm ctrl}\) be the measured phase per repetition on qubit \(i\), and \(t_{\rm CZ}\) the compiled CZ duration. The stored parameters are
\[
\begin{aligned}
\phi&=(s_1-s_0)+6\pi\zeta_{ij}t_{\rm CZ},\\
\eta_i&=z_{\rm ctrl}-(s_1-s_0)/2,\qquad \eta_j=s_0.
\end{aligned}
\]
After the ideal CZ, the simulator applies a controlled-phase rotation \(\operatorname{diag}(1,1,1,e^{i\phi_*})\) with \(\phi_*=\phi-2\pi\zeta_{ij}t_{\rm CZ}\). It then applies \(R_Z(\eta_i)\) and \(R_Z(\eta_j)\) on the respective endpoints and the measured spectator \(R_Z\) rotation. This specifies the simulator's phase convention. Virtual \(R_Z\) has no additional gate-local error, and native \(R_{ZZ}\) has no additional nominal coherent residual beyond the time-dependent evolution above.

\noindent\textbf{Relaxation and stochastic channels.}
We fit \(T_1\) from excited-state population decay, using the provider value if the fit fails, and cap the provider's \(T_2\) at \(2T_1\). The pure-dephasing rate is \(T_\phi^{-1}=T_2^{-1}-(2T_1)^{-1}\), with a numerical floor of \(10^{-9}\,\mathrm{s}^{-1}\). Over duration \(\tau\), the pure-dephasing channel applies \(Z\) with probability \((1-e^{-\tau/T_\phi})/2\), and the amplitude-damping channel has damping parameter \(1-e^{-\tau/T_1}\). Pure dephasing is omitted during \(\mathrm{SX}\), \(X\), and native \(R_X\) drives; amplitude damping acts throughout.

For a one-qubit gate-error parameter \(r\), the simulator samples \(I,X,Y,Z\) with probabilities \(1-3r/2,r/2,r/2,r/2\), respectively. It uses the provider's \(\mathrm{SX}\) error as \(r\) for \(\mathrm{SX}\), \(X\), and native \(R_X\). For a native \(R_{ZZ}\) with reported error \(e\), it applies this channel independently to both endpoints with \(r=e/2\). For CZ, the constructed profiles instead use an independent \(Z\) flip on each endpoint with probability \(e_{\rm CZ}/2\). These mappings define the simulator's stochastic approximations; the reported error rate does not uniquely specify a physical noise channel.

\noindent\textbf{Measurement interface.}
To provide finite-shot responses, the measurement layer rotates the simulated trajectories into the requested basis, averages their outcome probabilities, and samples measurement outcomes for the requested shot budget. The learning model uses the resulting measurement features. The trajectory states remain inside the simulator; the model and optimizer receive neither noise parameters nor simulator gradients.

\softpara{Readout convention.}
The local simulator does not model readout errors, whereas QPU
measurements may contain them. Training scores and fidelity estimates
are computed from the returned measurement counts without readout-error
mitigation. Consequently, QPU-based fidelity estimates remain affected
by any readout errors present in those measurements.

\subsection{Optimization Hyperparameters}
\label{app:opt}

We train using AdamW with \((\beta_1,\beta_2)=(0.9,0.999)\)
and numerical epsilon \(10^{-8}\). We use one optimizer with two
nonoverlapping parameter groups. The probe-selection score head and
correction-action score heads use a learning rate of \(2\times10^{-3}\).
All remaining parameters, including the shared layers and probe- and
correction-angle heads, use \(5\times10^{-4}\). Weight decay is
\(10^{-5}\). The sampling
temperature is annealed from \(1.0\) to \(0.5\), with an entropy
regularization coefficient of \(10^{-3}\). Correction-action logits are
initialized with a bias toward \textsc{Off}. Exploration decreases during
training, but every executable probe candidate and legal correction action
retains a nonzero sampling probability.

The continuous and entropy-regularized discrete gradient
contributions are computed from the same parameter snapshot, following
Section~\ref{sec:discrete-learning} and Appendix~\ref{app:discrete}.
We add the contributions with equal weight, clip the global gradient
norm at \(2.0\), and perform one optimizer update.

The remaining numerical settings are:
\begin{itemize}
\item Initial action bias: We initialize the action-head biases to
1 for \textsc{Off} and 0 for the other options. To favor sparse initial
corrections, we additionally apply fixed logit offsets of \(-4.5\) for
\textsc{Fuse}, \(-4.5-\ln 3\) for each one-qubit \textsc{Insert}, and
\(-4.5-\ln 9\) for each two-qubit \textsc{Insert}. These offsets are
retained during training and deployment.
\item Reward moving average: The average is initialized to \(0\)
at the start of each independent training run and carried across training
updates. We first compute the current advantage using the previous
average, then update the average to \(0.9\) times its previous value plus
\(0.1\) times the current reward.
\item Reward safeguard: We use \(\varepsilon=10^{-4}\)
in Equation~\eqref{eq:pairedreward}. This denominator
safeguard is distinct from the exploration rate \(\epsilon_t\) and
AdamW's numerical epsilon.
\end{itemize}

\subsection{Full-scale Local-Training Configuration Details}
\label{app:full-scale}

For the full-scale experiments, we train a separate model for each backend for 100 updates. The default training objective is the \(\mathcal{O}_2\) local-Pauli fidelity proxy, comprising all one-qubit Pauli observables and neighboring two-qubit Pauli products. On the 11-qubit linear path selected for each QPU in Section~\ref{sec:setup}, every target circuit has a fixed pool of 120 executable probe candidates, and the selector chooses exactly 90 distinct candidates from that pool. The correction model operates on the full circuit-induced correction graph. The \(\mathcal{O}_2\) objective requires nine measurement settings, and each locally executed probe or objective-measurement setting uses 1024 shots.

The full-scale experiments use 100 training circuits and 25 fixed response profiles. Each profile is paired with four distinct training circuits, and each circuit--profile pair supplies one update, yielding 100 updates in total. This grouping emulates a short hardware collection window; the circuit responses are generated locally under the assigned fixed profile. At updates 20, 40, 60, 80, and 100, we evaluate the current model and \textsc{None} on the same \arxivnew{10} validation circuits under the most recently processed response profile, without updating the model. Thus, the validation circuits remain fixed, but the response profile changes between checkpoints. We adopt this design to emulate direct QPU training, where successive validation steps occur at different times and therefore may experience different noise profiles. We select the checkpoint with the largest mean paired increase in the local-Pauli fidelity proxy over \textsc{None} and freeze its weights before QPU testing.

Table~\ref{tab:appendix-full-config} summarizes the selected full-scale
operating point.

\begin{table}[t]
\caption{Full-scale local-training configuration.}
\label{tab:appendix-full-config}
\centering
\small
\setlength{\tabcolsep}{4pt}
\begin{tabular}{@{}P{\dimexpr0.75\columnwidth-\tabcolsep\relax}P{\dimexpr0.25\columnwidth-\tabcolsep\relax}@{}}
\toprule
Quantity & Setting \\
\midrule
Training circuits / updates
    & \(100 / 100\) \\
Response profiles / circuits per profile
    & \(25 / 4\) \\
Validation circuits / candidate checkpoints
    & \arxivnew{\(10\)}\( / 5\) \\
Retained / selected probe candidates
    & \(120 / 90\) \\
Default objective
    & \(\mathcal{O}_2\), 9 settings \\
Shots per probe or objective setting
    & \(1024\) \\
Angle-gradient measurements
    & \begin{tabular}[t]{@{}l@{}}
        Individual\\
        shifts
      \end{tabular}\\
Maximum shifted probe / correction angles per update
    & \(16 / 16\) \\
Correction hidden width / message-passing layers
    & \(32 / 2\) \\
Correction-angle range
    & \([-0.7,0.7]\,\mathrm{rad}\) \\
\bottomrule
\end{tabular}
\end{table}

For probe and correction angles separately, we sample 16 eligible
coordinates uniformly without replacement, or use all coordinates if
fewer are available. The sampled contributions are rescaled as described
in Appendix~\ref{app:traininglimits}. In Table~\ref{tab:ablation-summary}(c), the nominal
probe shot budget matches each arm's training shot count during both training
and deployment.

\subsection{QPU Cost Details}
\label{app:cost}

The per-shot timing estimates in Section~\ref{sec:costeval} come from earlier circuit runs. On \texttt{ibm\_marrakesh}, two 11-qubit circuit jobs at a \(100\,\mu\mathrm{s}\) repetition delay used 20 seconds of active QPU time for 147,456 shots and 14 seconds for 98,304 shots. On \texttt{ibm\_fez}, two circuit jobs at a \(250\,\mu\mathrm{s}\) repetition delay used 6 seconds for 16,384 shots and 19 seconds for 65,536 shots. For each pair, we divide the difference in active QPU time by the difference in shot count, assuming the same fixed job overhead. This gives approximately \(122\) and \(264\,\mu\mathrm{s}\) per additional shot, respectively.

The 30-update training run in \S\ref{sec:direct-qpu} used 39 minutes of active QPU time on marrakesh, including probe measurements and training-circuit executions but excluding held-out evaluation.

\subsection{QPU Training Configuration Details}
\label{app:qpu-config}
This subsection gives the measurement and update settings for the experiment in Section~\ref{sec:direct-qpu}. To simplify training, we restrict correction actions to \textsc{Off} and \textsc{Fuse}, use depth-14 circuits with fewer legal fusion locations, and estimate gradients for up to four sampled correction angles per circuit in each update. The training objective is the \(\mathcal{O}_2\) local-Pauli fidelity proxy, measured using nine settings with 1024 shots per setting. In this reduced experiment, the model learns to predict four probe angles, selected once before training using the uniform sampling rule in Appendix~\ref{app:traininglimits}. The remaining probe angles and the selected probe identities are fixed.

For each training update, we select four circuits from the 30-circuit training set, one from each family. We combine the training feedback from these four circuits to update the model parameters once. We repeat this process for 30 updates, selecting circuits from the same training set each time. The training circuits are therefore used 120 times in total, with some circuits used in multiple updates. Separately, for each training circuit, we sample at most four eligible correction locations and measure the gradient of each selected correction angle using individual parameter shifts, as described in Section~\ref{sec:trainingdetails}. We use 32 held-out test circuits, with eight from each family, to match the test-set size of the full-scale experiments. Training and test circuits use disjoint generation seeds.

\para{Held-out measurements.} For each test circuit, direct fidelity estimation~\cite{flammia2011} uses the classically computed ideal output state to sample 32 Pauli observables independently with replacement, with probabilities proportional to their squared ideal expectation values. The same sampled list is used for every checkpoint and \textsc{None}, with an independent 128-shot measurement batch for each sampled observable. This measurement configuration differs from that used in the full-scale experiments. Output-state fidelity is estimated by averaging the ratios of the measured Pauli expectations to their corresponding nonzero ideal expectations.

This test budget uses \(32\times32\times128=131{,}072\) shots to evaluate one checkpoint on all 32 test circuits, which costs about 16 seconds of active QPU time, excluding probe measurements and fixed job overhead. A separate \textsc{None} evaluation uses the same budget.

\subsection{Output-State Fidelity Estimation}
\label{app:estimators}
\label{app:fidelity}

This subsection gives the mirror-, Clifford-circuit, and near-Clifford estimators for the output-state fidelity defined in Eqn.~\eqref{eq:statefidelity}.  For mirror circuits, we estimate this fidelity from the observed probability of the ideal output bit string. For Clifford circuits, we estimate the same quantity from sampled stabilizer expectation values, while for bounded near-Clifford circuits, we use direct fidelity estimation~\cite{flammia2011}.

The measurement lists and shot budget follow Section~\ref{sec:evalmetric}.
All estimates are computed directly from the returned finite-shot counts,
without readout-error mitigation. The local simulator does not model
readout errors, whereas QPU measurements may contain them; consequently,
QPU-based fidelity estimates include any readout effects present in the
measured counts. A hat denotes a finite-shot estimate.

\medskip
\para{Mirror circuits.}
Let $x_C$ be the known ideal output bit string of the complete mirror, and let $\widehat p_{C,m}(x_C)$ denote its estimated output probability. The fidelity estimator is
\begin{equation}
\widehat F_{\rm mirror}(C,m)=\widehat p_{C,m}(x_C).
\label{eq:mirror-fidelity-estimator}
\end{equation}
This estimates the fidelity of the complete mirrored circuit, not only its forward half.

\para{Clifford circuits.}
Let $\mathcal{G}_C$ be the $2^n$-element stabilizer group of the ideal output, including the identity. Its elements are signed Pauli products with expectation $+1$ on the target state. The identity
\begin{equation}
|\psi_C\rangle\!\langle\psi_C|=2^{-n}\sum_{g\in\mathcal{G}_C}g
\label{eq:stabilizer-fidelity-identity}
\end{equation}
expresses the target projector as an average over this group. We define the fidelity estimator as the average of the measured expectation values of $L_C=64$ stabilizers sampled uniformly without replacement from this group:
\begin{equation}
\widehat F_{\rm Clifford}(C,m)=\frac{1}{L_C}\sum_{j=1}^{L_C}\widehat{\langle g_j\rangle}_{C,m}.
\label{eq:stabilizer-fidelity-estimator}
\end{equation}
The stabilizer list is drawn once for each circuit and reused for every method. Each expectation is a weighted average of the signed products of the measured $\pm1$ values on its non-identity factors, using the estimated outcome probabilities. The identity contributes one without a circuit execution.

\para{Near-Clifford circuits.}
We use direct fidelity estimation~\cite{flammia2011}. For each
unsigned Pauli product \(P\in\{I,X,Y,Z\}^{\otimes n}\), we let
\(\alpha_C(P)=\langle\psi_C|P|\psi_C\rangle\) be its classically
computed ideal expectation. We sample with probability
\begin{equation}
p_C(P)=\frac{\alpha_C(P)^2}{2^n}.
\label{eq:nearclifford-pauli-distribution}
\end{equation}
These probabilities sum to one because the ideal target is pure;
Pauli products with zero ideal expectation are never sampled.

For each circuit \(C\), we draw \(L_C^{\rm DFE}\) (= 32, in our experiments)
Pauli products independently with replacement. The draw count and sampled list are
fixed before hardware evaluation and shared by all compared methods.
Each non-identity measurement setting uses 1024 shots, as in
Section~\ref{sec:evalmetric}. Let
\(\widehat{\langle P_j\rangle}_{C,m}\) denote the Pauli expectation
estimated from the returned counts for method \(m\). We compute
\begin{equation}
\widehat F_{\rm NC}(C,m)
=\frac{1}{L_C^{\rm DFE}}\sum_{j=1}^{L_C^{\rm DFE}}
\frac{\widehat{\langle P_j\rangle}_{C,m}}{\alpha_C(P_j)}.
\label{eq:nearclifford-fidelity-estimator}
\end{equation}
Repeated draws retain their multiplicity in this average. The identity
contributes one without a QPU execution.

\subsection{Hardware Adaptation and Evaluation of~\cite{our-qcnc-26}}
\label{app:qcnc}

To adapt~\cite{our-qcnc-26} for our hardware setting, we replace its
custom sequence-dependent coherent-noise model with noise models derived
from IBM Fake Provider calibration snapshots~\cite{aersim}. We also replace its label generation based on unitary reconstruction from three probes with
approximate correction fitting from ideal and noisy density matrices
produced by Qiskit Aer~\cite{aersim}, using the six Pauli probe states
\(\{|0\rangle,|1\rangle,|+\rangle,|-\rangle,|+i\rangle,|-i\rangle\}\).
We extend the Transformer input representation to the richer gate set,
fix the sequence length to \(L=100\), and train a separate model for
each of the 11 physical qubits.
We retain the original regression objective, AdamW optimizer, cosine
learning-rate schedule, and \(1{,}000\) training epochs, but reduce the
batch size from \(10{,}000\) to \(256\).

We evaluate the adapted method on the same held-out circuits using
the same fidelity-estimation procedure as the main hardware comparison.
On the real QPUs, the adapted method achieves mean fidelities of
\(0.46\) on ibm\_marrakesh, \(0.43\) on ibm\_fez, and \(0.38\) on
ibm\_kingston, each below its corresponding \textsc{None} baseline.
Thus, our adaptation does not transfer successfully to the evaluated hardware setting. Given the extent of these changes, this result characterizes our adaptation rather than the published method, which was neither designed for nor evaluated on this hardware setting.

\end{document}